\documentclass[aps,prl,twocolumn,superscriptaddress,nofootinbib,floatfix,longbibliography]{revtex4-2}

\usepackage{amsmath,amssymb}
\usepackage{graphicx}
\usepackage{bm}
\usepackage{dsfont}
\usepackage{booktabs}
\usepackage{placeins}
\usepackage{xcolor}
\usepackage[colorlinks=true,linkcolor=blue,citecolor=blue,urlcolor=blue]{hyperref}

\newcommand{\bp}{\mathbf{p}}
\newcommand{\bk}{\mathbf{k}}
\newcommand{\bs}{\mathbf{s}}

\newcommand{\ba}{\mathbf{a}}
\newcommand{\fs}{\mathfrak{s}}

\newcommand{\bvt}{\bm{\vartheta}}
\newcommand{\thW}{\bm{\vartheta}_W}
\newcommand{\bPol}{\bm{\mathcal{P}}}

\newcommand{\bOm}{\bm{\Omega}}

\newcommand{\Ds}{\mathcal{D}_s}
\newcommand{\sC}{\mathsf{C}}
\newcommand{\sD}{\mathsf{D}}
\newcommand{\sA}{\mathsf{A}}
\newcommand{\sB}{\mathsf{B}}
\newcommand{\avg}[1]{\langle #1\rangle}
\newcommand{\T}{\mathsf{T}}
\newcommand{\Lop}{\hat{\mathbf L}}
\newcommand{\PLp}[1]{\mathrm{PL}_{#1}}
\newcommand{\unitmark}[1]{}

\begin{document}

\title{Einstein-like relations for spin transport of heavy quarks in the quark-gluon plasma}

\author{Mahesh Srikanth}
\email{mahesh.s@niser.ac.in}
\affiliation{School of Physical Sciences, National Institute of Science Education and Research, An OCC of Homi Bhabha National Institute, Jatni-752050, India}

\author{Sourav Dey}
\email{sourav.dey@niser.ac.in}
\affiliation{School of Physical Sciences, National Institute of Science Education and Research, An OCC of Homi Bhabha National Institute, Jatni-752050, India}
\affiliation{Department of Physics, Birla Institute of Technology and Science Pilani, Pilani Campus, Pilani, 333031, Rajasthan, India}
\affiliation{Tata Institute of Fundamental Research, Homi Bhabha Road, Mumbai, 400005, India}

\author{Arpan Das}
\email{arpan.das@pilani.bits-pilani.ac.in}
\affiliation{Department of Physics, Birla Institute of Technology and Science Pilani, Pilani Campus, Pilani, 333031, Rajasthan, India}

\author{Hiranmaya Mishra}
\email{hiranmaya@niser.ac.in}
\affiliation{School of Physical Sciences, National Institute of Science Education and Research, An OCC of Homi Bhabha National Institute, Jatni-752050, India}

\author{Amaresh Jaiswal}
\email{a.jaiswal@niser.ac.in}
\affiliation{School of Physical Sciences, National Institute of Science Education and Research, An OCC of Homi Bhabha National Institute, Jatni-752050, India}

\date{\today}


\begin{abstract}
Heavy-quark momentum and spin diffusion in the quark-gluon plasma probe the same color-field correlators but are dominated by chromoelectric and chromomagnetic fluctuations, respectively. We derive the coupled Fokker-Planck equation and generalized Einstein relations. For electric kicks, Larmor precession reverses the Thomas-Wigner rotation and the sign of momentum-spin covariance without changing the leading electric spin-relaxation rate. With lattice QCD input, we find that bottom quarks retain most of their polarization in an expanding plasma, but charm quarks lose most of it above 400~MeV.
\end{abstract}


\maketitle


\unitmark{L1}
\textit{Introduction.}---Heavy quarks (HQs) are created in the earliest stage of a relativistic heavy-ion collision and, because their mass ($M$) is much larger than the temperature ($T$), they propagate through the quark-gluon plasma (QGP) as Brownian particles~\cite{Svetitsky:1987gq, Moore:2004tg, vanHees:2005wb, Rapp:2018qla, Dong:2019unq, Cao:2018ews, He:2022ywp, Das:2024vac}. A thermal kick from the medium, $|\bk|\sim T$, is small compared with the thermal momentum of the HQ, $|\bp|\sim\sqrt{MT}$. In this scenario, the Boltzmann equation reduces to a Fokker-Planck (FP) equation governed by a drag coefficient $\gamma$ and a momentum-diffusion coefficient $\kappa$, tied by the Einstein relation $\kappa=2MT\gamma$~\cite{Svetitsky:1987gq, Moore:2004tg, GolamMustafa:1997id, Roy:1997hj}. At leading order in $1/M$, $\kappa$ is the chromoelectric correlator $\kappa_E$; the chromomagnetic correlator $\kappa_B$ enters at relative order $T/M$~\cite{Casalderrey-Solana:2006rq, Caron-Huot:2009uh, Bouttefeux:2020ycy}. Both have now been computed in lattice QCD~\cite{Altenkort:2023oms, Altenkort:2023eav, Banerjee:2022gen, Bollweg:2025hqd}.

The HQ spin has become an observable in its own right. Global hyperon polarization and vector-meson spin alignment~\cite{STAR:2017ckg, STAR:2018gyt, STAR:2019erd, ALICE:2019onw} have made spin a probe of the QGP and have driven the development of spin hydrodynamics and spin kinetic theory~\cite{Becattini:2007sr, Becattini:2013fla, Florkowski:2017ruc, Florkowski:2018fap, Bhadury:2020puc, Bhadury:2022ulr, Weickgenannt:2020aaf, Weickgenannt:2021cuo, Weickgenannt:2022zxs, Chen:2015gta, Weickgenannt:2024ibf, Jaiswal:2012qm}. For heavy flavor, the first measurement of $D^{*+}$ spin alignment~\cite{ALICE:2025cdf} has motivated descriptions in which the HQ spin performs rotational Brownian motion with a phenomenological relaxation time~\cite{Liu:2024hii, Dey:2025ail, Li:2025rot, Jaiswal:2026ixt, Sahoo:2026jpsi}. Microscopically, HQ spin relaxation through the chromomagnetic coupling has been computed at weak coupling~\cite{Hongo:2022izs}, and the Thomas precession induced by the random kicks of a torque-free HQ has been shown to give a spin-relaxation time $\tau_s=2(M/T)^2\tau_p$, with $\tau_p=1/\gamma$~\cite{Kumar:2026spin}. For light quarks, whose spin is locked to the momentum, every deflection turns the spin~\cite{Liu:2026slow}.

In this Letter, we derive the spin rotation induced by a momentum kick, first in kinetic theory and then from the scattering amplitude, and establish the resulting transport theory. We find that (i) in a torque-free kinetic description, angular-momentum balance fixes the displacements of the colliding particles to first order in the momentum transfer and yields the Thomas-Wigner rotation underlying Ref.~\cite{Kumar:2026spin}. (ii) This rotation coincides with that generated by the scalar convection term of the Dirac vertex. For chromoelectric exchange, Larmor precession in the motional color field reverses the rotation. (iii) The joint momentum-spin FP equation obeys generalized Einstein relations. Remarkably, the reversal leaves the leading-order electric spin-relaxation rate unchanged but reverses the sign of mixed momentum-spin diffusion. (iv) Including the direct chromomagnetic coupling reveals that momentum and spin diffusion probe the same color-field correlators with competing hierarchies. Chromoelectric fluctuations dominate momentum diffusion, whereas chromomagnetic fluctuations dominate spin relaxation. We use lattice inputs to determine the leading-order spin-relaxation times, without fitted parameters.


\unitmark{L2}
\textit{Kinetic theory.}---Near kinetic equilibrium a HQ has energy $E_p\simeq M$, momentum $|\bp|\sim\sqrt{MT}$, and velocity $v\sim\sqrt{T/M}$. Its thermal wavelength $\sim1/\sqrt{MT}$ is short compared with the range $\sim1/T$ of its interactions, so its orbital motion is semiclassical~\cite{Daddi-Hammou:2025hdz}, whereas its spin remains a quantum degree of freedom. We describe the HQ by a distribution function $f_Q(x,p,s)$, with the phase-space measure $d\Gamma=dP\,dS$, where $s$ is the spin four-vector and $\fs$, $|\fs|=\sqrt3$, the rest-frame spin, defined by the boost from the rest frame of the medium~\cite{Bhadury:2020puc, Weickgenannt:2020aaf, Ekman:2017kxi}; a density matrix $\tfrac12(1+\bPol\cdot\bm\sigma)$ corresponds to $f_Q\propto1+\bPol\cdot\fs$ [Sec.~S1 of the Supplemental Material~\cite{SM}]. We set $c=k_B=1$ and keep $\hbar$ in the angular momentum.
The distribution function obeys $p\cdot\partial f_Q=C[f_Q]$ with
\begin{align}
C[f_Q] &=\!\int d\Gamma_2\,d\Gamma_3\,d\Gamma_4\,\mathcal W\,\big[f_Q(x+a_3,p_3,s_3)\nonumber\\
&\times f_l(x+a_4,p_4,s_4)-f_Q(x,p,s)\,f_l(x,p_2,s_2)\big],
\label{eq:collision}
\end{align}
where $\mathcal W$ is the transition rate, $(p,s)$ and $(p_3,s_3)$ refer to the incoming and outgoing HQ, and labels 2 and 4 to a medium parton of mass $m$ with distribution $f_l$. The incoming particles meet at $x$, whereas the outgoing ones emerge at $x+a_3$ and $x+a_4$.

The displacements $a_3$ and $a_4$ originate from the frame dependence of the position of a spinning particle. The HQ's center of energy is displaced from its covariant center by the M{\o}ller shift $\hbar(\mathbf{p}\times\mathbf{s})/(2ME_p)$~\cite{Moller:1949, Pryce:1948pf, Lorce:2018zpf, Lorce:2021gxs}. A momentum kick changes this shift and, through angular-momentum balance, induces a displacement of the covariant center~\cite[Sec.~S2]{SM}. For $m\sim gT$, the estimated displacements are parametrically smaller than the weak-coupling transport mean free path of thermal partons~\cite{Arnold:2000dr}. In a homogeneous medium, $f_l$ is independent of position, so that $a_4$ drops out of Eq.~\eqref{eq:collision} exactly. Similarly, integrating over the HQ position eliminates $a_3$ by a translation of the integration variable~\cite[Sec.~S5]{SM}. The resulting transport equation retains the spin rotation accompanying the momentum kick.


\unitmark{L3}
\textit{Torque-free spin kick.}---We first derive the spin kick assuming that the momentum transfer exerts no torque about the instantaneous covariant center of the HQ~\cite[Sec.~S2]{SM}. A HQ with covariant center $y$, defined by the Tulczyjew condition $\Sigma^{\mu\nu}p_\nu=0$ \cite{tulczyjew1959motion}, carries angular momentum $J^{\mu\nu}=(y\wedge p)^{\mu\nu} +\frac{\hbar}{2}\Sigma^{\mu\nu}$, with $(a\wedge b)^{\mu\nu}\equiv a^\mu b^\nu-a^\nu b^\mu$ and $\Sigma^{\mu\nu}=\epsilon^{\mu\nu\alpha\beta}s_\alpha p_\beta/M$. Let it receive the momentum $dp$, with $p\cdot dp=0$, from a force applied at $y$. With no torque about $y$, $J$ changes only by the moment of force, $dJ=y\wedge dp$, so that $dy\wedge p+\tfrac\hbar2d\Sigma=0$. The Pauli--Lubanski projection annihilates any term of the form $a\wedge p$ and thus determines $ds^\mu$. Contracting the balance equation with $p_\nu$ and choosing $dy\cdot p=0$ then fixes $dy^\mu$. We obtain
\begin{equation}
ds^\mu=-\frac{(s\cdot dp)\,p^\mu}{M^2},\quad~ dy^\mu=\frac{\hbar}{2M^3}\,\epsilon^{\mu\nu\alpha\beta}p_\nu\,dp_\alpha\,s_\beta .
\label{eq:FW}
\end{equation}
Among equal-time shifts linear in spin and proportional to $\bp\times\fs$, conservation of spin length for arbitrary impulses uniquely selects the covariant center~\cite[Sec.~S2]{SM}. The spin undergoes torque-free Fermi-Walker transport. In the instantaneous HQ rest frame, the covariant center shifts by $\hbar\,\fs\times d\bp/(2M^2)$, leaving the center of energy fixed. In terms of the rest-frame spin, Eq.~\eqref{eq:FW} describes Thomas precession, $d\fs=d\bvt\times\fs$, with $d\bvt=(d\bp\times\bp)/[M(E_p+M)]$. This rotation arises because the boosts from the medium frame to the HQ rest frames before and after a deflection do not commute~\cite{Thomas:1926dy, Jackson:1998nia}.

Integrating Eq.~\eqref{eq:FW} along the velocity-space geodesic from $p$ to $p'=p+k$ yields the Wigner rotation $R=L^{-1}(p')\,B\,L(p)$. Here $B$ is the pure boost in the $p$--$p'$ plane that maps $p$ to $p'$, and $L(p)$ is the standard boost from the medium rest frame. The spin $\fs$ rotates about $\bk\times\bp$ through an angle given by
\begin{equation}
\tan\frac{|\bvt|}{2}=\frac{|\bk\times\bp|}{(E_p+M)(E_{p'}+M)-\bp\cdot\bp'} ,
\label{eq:Wigner}
\end{equation}
exactly and at finite $k$. The kick is reversible, $\bvt(\bp',\bp)=-\bvt(\bp,\bp')$, and to first order $\bvt=\thW\equiv\bk\times\bp/[M(E_p+M)]$. To first order in the momentum transfer, the integrated shift coincides with the displacement $a_3$ of Eq.~\eqref{eq:collision}. Separate angular-momentum conservation about the collision point holds to first order in the momentum transfer. Beyond this order, the displacement of the covariant center generates a finite moment of the force. Imposing exact separate conservation for a finite kick would generically violate the fixed-spin-length constraint~\cite[Sec.~S2]{SM}.


\unitmark{L4}
\textit{Thomas and Larmor terms.}---The scattering amplitude incorporates the torque neglected in the preceding kinetic description. The HQ scatters off a medium parton through $t$-channel gluon exchange, with the vertex $\bar u(p')\gamma^\mu t^au(p)$. Its spin-dependent part couples to the chromoelectric field ($\mathbf E$) through the spin-orbit coupling and to the chromomagnetic field ($\mathbf B$) through the magnetic moment~\cite[Sec.~S3]{SM}. We first consider an exchange without chromomagnetic field, e.g., longitudinal gluons in Coulomb gauge, which carry the momentum transfer at leading order in $1/M$~\cite{Casalderrey-Solana:2006rq, Caron-Huot:2009uh}. Only $\gamma^0$ then enters, and in the canonical basis
\begin{align}
&\bar u(p')\gamma^0u(p)=N\,\chi'^\dagger e^{-i\bm\sigma\cdot\bvt/2}\chi,\nonumber\\
&\tan\frac{|\bvt|}{2}=\frac{|\bp\times\bp'|}{(E_p+M)(E_{p'}+M)+\bp\cdot\bp'},
\label{eq:Dirac}
\end{align}
with $\bvt\parallel\bp\times\bp'$ and $N>0$ independent of the spin. The rest-frame spin is again turned by an exact, reversible rotation, and the rate does not depend on the HQ spin. To first order in momentum transfer, $\bvt=\lambda_D\thW$ with
\begin{equation}
\lambda_D=-\frac{M}{E_p}=\underbrace{\,1\,}_{\rm Thomas}\;\underbrace{-\;\frac{E_p+M}{E_p}}_{\rm Larmor}.
\label{eq:lamD}
\end{equation}
The two terms in above equation arise from the Gordon decomposition of the vector current. The convection current, proportional to the scalar vertex $\bar u(p')u(p)$, generates the exact Wigner rotation in Eq.~\eqref{eq:Wigner}. For a chromoelectric impulse, the Bargmann--Michel--Telegdi (BMT) equation~\cite{Jackson:1998nia, Bargmann:1959gz} gives $\lambda=1-g_{\rm BMT}(E_p+M)/(2E_p)$ to first order in the momentum transfer. The first term describes torque-free Thomas precession ($g_{\rm BMT}=0$) and the second, Larmor precession ($g_{\rm BMT}\neq0$) in the motional chromomagnetic field in the HQ rest frame. For a Dirac quark ($g_{\rm BMT}=2$), the latter arises from the magnetization term $i\sigma^{\mu\nu}k_\nu/(2M)$ and overcompensates the Thomas rotation, reversing its sense. In heavy-quark effective theory (HQET), $g_{\rm BMT}=2c_F$, where $c_F$ is the chromomagnetic coefficient. In the static limit, $\lambda\to-c_S$, with $c_S=2c_F-1$ fixed by reparametrization invariance~\cite{Luke:1992cs, Manohar:1997qy}. The Gromes relation similarly constrains the spin-orbit potentials of heavy quarkonium~\cite{Eichten:1980mw, Gromes:1984ma}. Larmor precession in the medium-frame field $\mathbf B$ constitutes the chromomagnetic channel discussed below.

By reversibility, the first-order rotation angle evaluated at the midpoint momentum $\bp+\bk/2$ is accurate to $O(k^2)$ (End Matter~A). The rest-frame spin then changes by
\begin{equation}
\delta\fs_m=H_{mi}k_i+E_{mij}k_ik_j+\mathcal O(k^3),
\label{eq:HE}
\end{equation}
where $H_{mi}=c_p\big[p_m\fs_i-\delta_{mi}(\bp\cdot\fs)\big]$, so that $H_{mi}k_i=(\lambda\thW\times\fs)_m$. The kick coefficient is $c_p=\lambda/[M(E_p+M)]$, with $\lambda=1$ for the torque-free kick and $\lambda=\lambda_D$ for the Dirac kick. The quadratic term $E_{mij}k_i k_j$ (End Matter~A) accounts for the second-order correction to the rotation angle and includes $\tfrac12\bvt\times(\bvt\times\fs)$ to preserve $|\fs|$. A longitudinal kick leaves the spin unchanged. A transverse kick deflects the momentum by $|\bk_\perp|/|\bp|\sim(T/M)^{1/2}$, whereas the Thomas-Wigner rotation angle is parametrically smaller, $|\thW|=(E_p/M-1)\,|\bk_\perp|/|\bp|\sim(T/M)^{3/2}$. The spin is therefore a slow variable.


\unitmark{L5}
\textit{Fokker-Planck equation.}---Integrating Eq.~\eqref{eq:collision} over the HQ position in a homogeneous medium using translation symmetry and summing over the spins of the unpolarized partons yields the master equation~\cite[Sec.~S5]{SM}. For the position-integrated HQ distribution, denoted by $f_Q$, we obtain
\begin{align}
\partial_tf_Q=\int d^3k\,\big[&w(\bp+\bk,\fs+\delta\fs;\bk)\,f_Q(\bp+\bk,\fs+\delta\fs)\nonumber\\
&-w(\bp,\fs;\bk)\,f_Q(\bp,\fs)\big],
\label{eq:master}
\end{align}
where $w(\bp,\fs;\bk)$ is the rate at which a HQ in state $(\bp,\fs)$ transfers momentum $\bk$ to the medium. For either kick, the precollision spin in the gain term is $\fs+\delta\fs=R\big(\bvt(\bp,\bp+\bk)\big)\fs$. By reversibility of the amplitude and kick, the gain rate equals the loss rate at $(\bp+\bk,\fs+\delta\fs)$. The rotation has unit Jacobian. Expanding to second order in $k$~\cite[Sec.~S6]{SM}, we obtain the joint FP equation in $\xi^\alpha=(\bp,\fs)$,
\begin{equation}
\partial_tf_Q=\partial_{\xi^\alpha}\big(\sC_\alpha f_Q\big)+\tfrac12\partial_{\xi^\alpha}\partial_{\xi^\beta}\big(\sD_{\alpha\beta}f_Q\big),
\label{eq:FP}
\end{equation}
with drift and diffusion
\begin{equation}
\sC=\!\begin{pmatrix}\sA_a\\ H_{ia}\sA_a-E_{iab}\sB_{ab}\end{pmatrix}\!,\quad
\sD=\!\begin{pmatrix}\sB_{ab}&\sB_{ac}H_{jc}\\ H_{ic}\sB_{cb}&H_{ia}\sB_{ab}H_{jb}\end{pmatrix}\!,
\label{eq:CD}
\end{equation}
where $\sA_a=\int d^3k\,w\,k_a$ and $\sB_{ab}=\int d^3k\,w\,k_ak_b$ are the usual momentum drag and diffusion coefficients. 

When momentum transfer fixes the spin rotation, the kick tensors $H$ and $E$ determine all spin and mixed coefficients from the momentum drift and diffusion. Direct chromomagnetic torque contributes separately. For a spin-independent rate $w$ in an isotropic medium, $\sA_a=\gamma(|\bp|)p_a$ and $\sB_{ab}=\kappa_L\hat p_a\hat p_b +\kappa_T(\delta_{ab}-\hat p_a\hat p_b)$. The drag exerts no torque ($H_{ia}\sA_a=0$), and the second-order correction to the rotation angle averages to zero. Thus, we find that only $\kappa_T$ enters the spin sector (End Matter~B),
\begin{align}
\sC^s_m&=\tfrac12c_p^2\kappa_T\big[\bp^2\fs_m+(\bp\cdot\fs)\,p_m\big],\label{eq:Cs}\\
\sD^{ss}_{mn}&=c_p^2\kappa_T\big[\bp^2\mathcal M_{mn}-(\bp\times\fs)_m(\bp\times\fs)_n\big],\label{eq:Dss}\\
\sD^{ps}_{am}&=c_p\kappa_T\big[p_m\fs_a-\delta_{am}(\bp\cdot\fs)\big],\label{eq:Dps}
\end{align}
with $\mathcal M_{mn}=\fs^2\delta_{mn}-\fs_m\fs_n$. In the above equations, the spin drift and diffusion are quadratic in $c_p$, whereas the mixed diffusion is linear in $c_p$. For $\mathbf{p}=p\hat{\mathbf{z}}$ and $\mathbf{s}=s\hat{\mathbf{x}}$, Eq.~\eqref{eq:Dps} gives $D^{ps}_{xz}=c_p\kappa_T ps$. At fixed $\kappa_T$, Eq.~\eqref{eq:lamD} then implies $ D^{ps}_{xz,\mathrm{Dirac}}/D^{ps}_{xz,\mathrm{Thomas}} =-M/E_p$. Thus, although the two kicks yield identical leading-order electric spin-relaxation rates, they generate momentum-spin correlations of opposite sign. At fixed initial momentum and spin, the electric contribution to mixed diffusion therefore distinguishes the two mechanisms of spin rotation. The direct chromomagnetic coupling contributes separately to this covariance~\cite[Sec.~S8]{SM}.

From detailed balance with thermal partons, we derived the generalized Einstein relation $\sC_\alpha=-\tfrac12\partial_{\xi^\beta}\sD_{\alpha\beta} -\tfrac12\sD_{\alpha\beta}\partial_{\xi^\beta}\psi$, with $\psi=-E_p/T$~\cite[Sec.~S7]{SM}. For the momentum drag, we obtained $\gamma=\kappa_L/(2E_pT)-\kappa_L'/(2|\bp|) -(\kappa_L-\kappa_T)/\bp^2$, recovering $\kappa=2\gamma MT$ for $E_p\simeq M$ and constant $\kappa_L=\kappa_T=\kappa$. For spin, we verified that $\sC^s_m=-\tfrac12\partial_{\fs_n}\sD^{ss}_{mn}$ holds identically since rotations preserve the unpolarized equilibrium $f_Q\propto e^{-E_p/T}$. After momentum relaxation, we set $f_Q\simeq f_{\rm eq}(\bp)\,\chi(\fs,t)$. Averaging Eqs.~\eqref{eq:Cs} and \eqref{eq:Dss} over $f_{\rm eq}$, we obtained
\begin{equation}
\partial_t\chi=\Ds\,(\fs\times\partial_{\fs})^2\chi,
\qquad \Ds=\tfrac13\avg{\kappa_T\,c_p^2\,\bp^2}.
\label{eq:chiFP}
\end{equation}
The polarization decays as $e^{-t/\tau_{\rm pol}}$, with $\tau_{\rm pol}=1/(2\Ds)$ and rotational diffusion time $\tau_s=1/\Ds=2\tau_{\rm pol}$. For $E_p\simeq M$ and $\kappa=2\gamma MT$, we found $\Ds=\tfrac12\lambda^2\gamma(T/M)^2$ and hence $\tau_s=2(M/T)^2\tau_p/\lambda^2$, recovering the result of Ref.~\cite{Kumar:2026spin} for $|\lambda|=1$. With $\bp^2\sim MT$, the momentum, mixed, and spin blocks act at rates $\gamma$, $\gamma T/M$, and $\gamma(T/M)^2$, respectively. Thus, in the electric channel, momentum randomization requires $\sim M/T$ kicks and spin randomization $\sim(M/T)^3$.


\unitmark{L6}
\textit{Chromomagnetic channel.}---For chromoelectric exchange, the Dirac vertex adds Larmor precession in the motional field to the torque-free Thomas rotation. We now include the direct chromomagnetic coupling $-c_Fg\bm\sigma\cdot\mathbf B/(2M)$. At leading order, it rotates the spin by $-c_Fg\mathbf B\,dt/M$ without momentum transfer, generating isotropic rotational noise, $\avg{d\vartheta_id\vartheta_j}=c_F^2\kappa_B\delta_{ij}\,dt/M^2$. The same correlator $\kappa_B$ determines the magnetic contribution to momentum diffusion~\cite{Bouttefeux:2020ycy,Bollweg:2025hqd,Laine:2021uzs}. Combining the magnetic and spin-orbit couplings, we recovered the nonrelativistic BMT equation with $g_{\rm BMT}=2c_F$. The magnetic term describes pure Larmor precession, whereas the spin-orbit coefficient $c_S=2c_F-1$ combines the Larmor ($2c_F$) and Thomas ($-1$) contributions (End Matter~C). Since $\avg{E_iB_j}=0$ in an isotropic, parity-invariant medium, we added the two channels to obtain Eq.~\eqref{eq:chiFP} with
\begin{equation}
\Ds=\mathcal D_E+\mathcal D_B,\quad~
\mathcal D_E=\frac{c_S^2\kappa_E\,T}{4M^3},\quad~
\mathcal D_B=\frac{c_F^2\kappa_B}{2M^2},
\label{eq:DEB}
\end{equation}
at leading order in each channel. We verified that the magnetic channel also satisfies the generalized Einstein relation. For its polarization relaxation rate $2\mathcal D_B$, we recovered the weak-coupling prefactor per logarithmic momentum interval of Ref.~\cite{Hongo:2022izs}. We discuss the infrared sensitivity in Ref.~\cite[Sec.~S8]{SM}. Equation~\eqref{eq:DEB} establishes an Einstein-like relation for spin transport and constitutes one of the central results of the present work.

The momentum-diffusion coefficient $\kappa=\kappa_E+\kappa_{\rm mag}$ fixes the drag $\gamma=\kappa/(2MT)$, where $\kappa_{\rm mag}=\tfrac23\avg{\mathbf v^2}\kappa_B=2T\kappa_B/M$ at leading order~\cite{Bouttefeux:2020ycy, Bollweg:2025hqd}. We found that the same two correlators govern spin diffusion with the hierarchy reversed,
\begin{equation}
\Ds=\frac{c_S^2\,(T/M)^2\,\kappa_E+c_F^2\,\kappa_{\rm mag}}{4MT}.
\label{eq:Ds12}
\end{equation}
This reversal has a simple physical origin. For a stationary heavy quark, the chromoelectric field directly changes the momentum, whereas the chromomagnetic field directly rotates the spin. Both the magnetic force and the electric spin-orbit precession are linear in velocity at leading order. Consequently, thermal averaging suppresses the magnetic contribution to $\kappa$ and the electric contribution to $\Ds$ by a relative factor of order $\avg{\mathbf v^2}\sim T/M$. Given $\kappa_E$, $\kappa_B$, and the matching coefficients, we can thus predict spin relaxation without additional parameters.

\begin{figure}[t]
\includegraphics[width=\columnwidth]{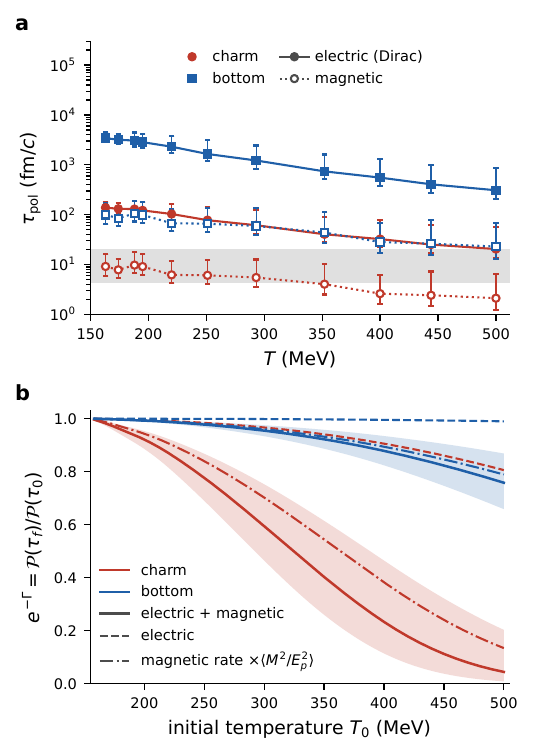}
\vspace{-0.7cm}
\caption{(a) Polarization relaxation time $\tau_{\rm pol}=1/(2\mathcal D)$ of charm (circles) and bottom (squares) quarks in the electric (filled, solid) and magnetic (open, dotted) channels, from the lattice $\kappa_E$ and $\kappa_B$ of Ref.~\cite{Bollweg:2025hqd} (error bars: lattice uncertainty only), with $c_F=c_S=1$, $m_c=1.27$~GeV, $m_b=4.18$~GeV, and the relativistic average~\eqref{eq:Rfac} for the Dirac kick. Gray band: QGP lifetime for $T_0=300$--$500$~MeV. (b) Memory factor $e^{-\Gamma}$, the fraction of an initial polarization that survives a boost-invariant expansion from $T_0$ at $\tau_0=0.6~\mathrm{fm}/c$ to $T_f=155$~MeV, Eq.~\eqref{eq:Gamma}: both channels (solid lines, lattice bands), the electric channel alone (dashed), and both channels with the magnetic rate multiplied by $\avg{M^2/E_p^2}$, an illustrative $\mathcal O(T/M)$ correction (dash-dotted).}
\label{fig:taus}
\vspace{-0.5cm}
\end{figure}

\unitmark{L7}
\textit{Estimates.}---We evaluated Eq.~\eqref{eq:DEB} for the Dirac kick using the $(2+1)$-flavor HotQCD correlators~\cite{Bollweg:2025hqd}, $c_F=c_S=1$, and the quark masses of Ref.~\cite{Kumar:2026spin}. For the electric channel, we used the relativistic average in Eq.~\eqref{eq:chiFP} with $\kappa_T=\kappa_E$ (End Matter~B). We report $\tau_{\rm pol}$ in Fig.~\ref{fig:taus}(a) and Table~S3~\cite{SM}. For $T=163$--$500$~MeV, we obtained electric relaxation times $\tau_{\rm pol}\approx140$--$20~\mathrm{fm}/c$ for charm and $3.4\times10^3$--$310~\mathrm{fm}/c$ for bottom, compared with $\tau_p\approx0.7$--$1.4$ and $2.4$--$4.9$~fm/$c$, respectively. Magnetic relaxation is $10$--$17$ times faster for charm ($9$--$2~\mathrm{fm}/c$) and $13$--$38$ times faster for bottom ($100$--$23~\mathrm{fm}/c$). For the torque-free kick~\cite{Kumar:2026spin}, we found the same leading-order electric rate ($\lambda^2=c_S^2=1$ in the static limit) but smaller relativistic corrections. For boost-invariant cooling, $T=T_0(\tau_0/\tau)^{1/3}$, we integrated Eq.~\eqref{eq:chiFP} to obtain $\mathcal P(\tau_f)=e^{-\Gamma}\mathcal P(\tau_0)$, with
\begin{equation}
\Gamma=\int_{\tau_0}^{\tau_f}\frac{d\tau}{\tau_{\rm pol}}
=6\tau_0T_0^3\int_{T_f}^{T_0}dT\,\frac{\Ds(T)}{T^4}.
\label{eq:Gamma}
\end{equation}
Figure~\ref{fig:taus}(b) shows the survival fraction $e^{-\Gamma}$ of an initial polarization, potentially induced by the early magnetic field~\cite{Liu:2024hii,Dey:2025ail}. At $T_0=500$~MeV, bottom quarks retain $0.76$ ($0.66$--$0.87$) of their polarization, with depolarization arising almost entirely from the magnetic channel. For charm, we obtained $e^{-\Gamma}=0.045$ ($0.009$--$0.20$), $0.23$ ($0.11$--$0.46$), and $0.59$ ($0.46$--$0.75$) at $T_0=500$, $400$, and $300$~MeV, respectively. Electric channel alone would yield survival fractions of $0.81$, $0.91$, and $0.97$, respectively.

These ranges reflect only lattice uncertainties. Matching $c_F^2\kappa_B$ introduces relative corrections of order $\alpha_s(M)$ to the magnetic rate~\cite{Bollweg:2025hqd, Laine:2021uzs}. HQ motion through the fields introduces corrections of order $\avg{\mathbf v^2}$, which ranges from $0.3$ to $0.6$ for charm at $T=163$--$500$~MeV. The electric contribution enters at the same relative order, with $\mathcal R_D=0.25$--$0.58$ for charm. To illustrate finite-mass effects, we included time dilation of the magnetic precession at fixed noise, $\mathcal D_B\to\avg{M^2/E_p^2}\mathcal D_B$. This raised $e^{-\Gamma}$ for charm to $0.38$ ($0.13$) at $T_0=400$ ($500$)~MeV and for bottom to $0.79$ at $500$~MeV~\cite[Sec.~S10]{SM}. The charm--bottom contrast remains robust, although the theoretical uncertainty for charm is comparable to the lattice band.

A rotational diffusion fit to $D^{*+}$ spin alignment yielded the order-of-magnitude estimate $\tau_s\simeq1.3~\mathrm{fm}/c$ in the charm rest frame~\cite{Dey:2025ail}. With lattice input, we found longer relaxation times in both channels, with $\tau_s=2\tau_{\rm pol} \approx4$--$20~\mathrm{fm}/c$ for the faster magnetic channel. A quantitative comparison with vector-meson spin alignment requires dynamical modeling of light-antiquark polarization and hadronization.


\unitmark{L8}
\textit{Summary and outlook.}---We showed that a transverse momentum kick induces a Thomas-Wigner rotation of the heavy-quark spin in torque-free kinetic theory. To first order in momentum transfer, angular-momentum balance fixes the outgoing particles' microscopic displacements. In a homogeneous medium, spatial integration eliminates these displacements. We recovered the same rotation from the scalar convection term of the Dirac vertex. For chromoelectric exchange, Larmor precession in the motional color field reverses this rotation, giving $\lambda_D=-M/E_p$. For both kicks, we derived the joint momentum-spin FP equation and established generalized Einstein relations in a thermal medium. The spin relaxes through transverse momentum diffusion, while only the mixed diffusion term retains the sign of the kick. Including direct chromomagnetic torque, we obtained $\Ds=c_S^2\kappa_E T/(4M^3)+c_F^2\kappa_B/(2M^2)$ at leading order in each channel. The same two color-field correlators thus govern momentum and spin diffusion with opposite hierarchies. Using lattice inputs without fitted parameters, we found that for Bjorken cooling from $400$--$500$~MeV, bottom quarks retain most of their initial polarization, whereas charm quarks lose most of it. The $\mathcal O(T/M)$ corrections to the magnetic channel, momentum-spin correlations from mixed diffusion, spin coupling to medium gradients through the displacements $a_3$ and $a_4$, as in nonlocal collision terms~\cite{Weickgenannt:2020aaf, Weickgenannt:2021cuo}, and dynamical modeling of heavy-flavor spin observables are left for future work.


\begin{acknowledgments}
S.D. gratefully acknowledges the warm hospitality of IIT Gandhinagar, where part of this work was completed. S.D. and A.D. acknowledge the New Faculty Seed Grant (NFSG), NFSG/PIL/2024/P3825, provided by the Birla Institute of Technology and Science Pilani, Pilani Campus, India. A.D. and A.J. acknowledge the Anusandhan National Research Foundation (ANRF), Advanced Research Grant (ARG), project number ANRF/ARG/2025/000691/PS. A.J. gratefully acknowledges the Department of Atomic Energy (DAE), India, for financial support.
\end{acknowledgments}

\textit{Data availability.}---The lattice input for Fig.~\ref{fig:taus} is taken from Table~5 of the published version of Ref.~\cite{Bollweg:2025hqd}; the values used are listed in Table~S3 of the Supplemental Material~\cite{SM}.

\emph{AI Use Disclosure.}---The authors conceived and carried out this research and interpreted the results. Under the authors’ direction, Claude Opus 5.5 (Anthropic) assisted with numerical consistency checks, preparation of plots, and the drafting and refinement of portions of the Supplemental Material. The scientific ideas, theoretical framework, analytical derivations, and conclusions are entirely those of the authors. The authors reviewed and verified all AI-assisted content and take full responsibility for the accuracy and integrity of the work.


\bibliography{ref}

\setcounter{equation}{0}
\renewcommand{\theequation}{A\arabic{equation}}
\makeatletter\renewcommand{\theHequation}{EM.\arabic{equation}}\makeatother

\vspace{0.4cm}
\begin{center}\textbf{End Matter}\end{center}
\unitmark{EA}
\textit{Appendix A: Kick tensors.}---Latin indices are Euclidean and repeated indices are summed. A reversible rotation kick with the first-order angle $\bvt_1=c_p\,\bk\times\bp$ has $\bvt=\bvt_1+\bvt_2+\mathcal O(k^3)$ with
\begin{equation*}
\bvt_2=\tfrac12(\bk\cdot\partial_{\bp})\bvt_1=2e_p\,(\bp\cdot\bk)\,\bk\times\bp,\qquad e_p=\frac{c_p'}{4|\bp|},
\end{equation*}
where $c_p'=dc_p/d|\bp|$. This midpoint rule follows from reversibility, $R\big(\bvt(\bp',\bp)\big)=R^{-1}\big(\bvt(\bp,\bp')\big)$~\cite[Sec.~S4]{SM}. The torque-free kick, i.e., the Thomas term, has $c_p=1/[M(E_p+M)]$ and $e_p=-1/[4ME_p(E_p+M)^2]$, and the Dirac kick $c_p=-1/[E_p(E_p+M)]$ and $e_p=(2E_p+M)/[4E_p^3(E_p+M)^2]$. The finite rotation, $\delta\fs=(\bvt_1+\bvt_2)\times\fs+\tfrac12\bvt_1\times(\bvt_1\times\fs)+\mathcal O(k^3)$, gives Eq.~\eqref{eq:HE} with $E_{mij}=E^{\rm rot}_{mij}+E^{\rm comp}_{mij}$ and
\begin{align}
H_{mi}&=c_p\big[p_m\fs_i-\delta_{mi}(\bp\cdot\fs)\big],\label{eq:H}\\
E^{\rm rot}_{mij}&=e_p\big[p_m(p_i\fs_j+p_j\fs_i)-(\bp\cdot\fs)(p_i\delta_{mj}+p_j\delta_{mi})\big],\label{eq:Erot}\\
E^{\rm comp}_{mij}&=\frac{c_p^2}{4}\big[p_m(p_i\fs_j+p_j\fs_i)-2\delta_{ij}p_m(\bp\cdot\fs)\nonumber\\
&\quad+(\bp\cdot\fs)(\delta_{mi}p_j+\delta_{mj}p_i)-\bp^2(\delta_{mi}\fs_j+\delta_{mj}\fs_i)\big].\label{eq:Ecomp}
\end{align}
They satisfy $\fs_mH_{mi}=0$, $\partial_{\fs_m}H_{mi}=0$, $\fs_mE^{\rm rot}_{mij}=0$, and $2\fs_mE^{\rm comp}_{mij}+H_{mi}H_{mj}=0$: the kick is a rotation and $|\fs|$ is conserved to $\mathcal O(k^2)$. The transport coefficients contain $c_p$ linearly through $H$ in the mixed block and quadratically through $HH$ and $E^{\rm comp}$ in the spin blocks, whereas $E^{\rm rot}$ drops out in an isotropic medium (Appendix~B).

\unitmark{EB}
\textit{Appendix B: Contractions and thermal averages.}---For $\sB_{ab}=\kappa_L\hat p_a\hat p_b+\kappa_T(\delta_{ab}-\hat p_a\hat p_b)$ and $\sA_a\parallel p_a$,
\begin{align}
&H_{mi}\sA_i=0,\qquad E^{\rm rot}_{mij}\sB_{ij}=0,\qquad H_{mi}\sB_{ai}=\kappa_TH_{ma},\nonumber\\
&E^{\rm comp}_{mij}\sB_{ij}=-\tfrac12c_p^2\kappa_T\big[\bp^2\fs_m+(\bp\cdot\fs)p_m\big],\nonumber\\
&H_{mi}\sB_{ij}H_{nj}=c_p^2\kappa_T\big[\bp^2\mathcal M_{mn}-(\bp\times\fs)_m(\bp\times\fs)_n\big].
\label{eq:contr}
\end{align}
The first and third hold because $H_{mi}p_i=0$; the second because $p_i\sB_{ij}=\kappa_Lp_j$, so that $E^{\rm rot}_{mij}\sB_{ij}\propto(\sB\bp)\times\bp=0$; the last two because $\bvt_1=c_p\,\bk\times\bp$ involves only the component of $\bk$ across $\bp$, $\avg{\vartheta_{1m}\vartheta_{1n}}=c_p^2\kappa_T(\bp^2\delta_{mn}-p_mp_n)$. Moreover $-\tfrac12\partial_{\fs_n}(H_{mi}\sB_{ij}H_{nj})=-E^{\rm comp}_{mij}\sB_{ij}$, so that the spin drift~\eqref{eq:Cs} is $\sC^s_m=-E^{\rm comp}_{mij}\sB_{ij}$. Averaging over an isotropic momentum distribution with $\avg{p_ip_jh(|\bp|)}=\tfrac13\avg{\bp^2h}\delta_{ij}$ gives $\avg{\sC^s_m}=2\Ds\fs_m$ and $\tfrac12\avg{\sD^{ss}_{mn}}=\Ds\mathcal M_{mn}$, i.e., Eq.~\eqref{eq:chiFP}, with
\begin{equation}
\Ds=\frac13\avg{\kappa_T\,c_p^2\,\bp^2}=\frac{\kappa_TT}{4M^3}\,\mathcal R\Big(\frac TM\Big)
\label{eq:Rfac}
\end{equation}
for constant $\kappa_T$. For a J\"uttner distribution the torque-free kick has $\mathcal R=1-\tfrac{35}{16}(T/M)^2+\dots$, numerically $0.975$ ($0.864$) for charm and $0.997$ ($0.977$) for bottom at $T=163$ ($500$)~MeV, with $m_c=1.27$~GeV and $m_b=4.18$~GeV, and no term linear in $T/M$. The Dirac kick has $\mathcal R_D=1-5T/M+\tfrac{325}{16}(T/M)^2+\dots$, i.e., $0.577$ ($0.252$) for charm and $0.832$ ($0.597$) for bottom; the linear term comes from $\lambda_D^2=M^2/E_p^2$.

\unitmark{EC}
\textit{Appendix C: Magnetic versus electric channel.}---At order $1/M^2$ the spin Hamiltonian of a slow HQ in the color fields is~\cite{Manohar:1997qy}
\begin{equation}
H_s=-\frac{g}{M}\,\mathbf S\cdot\Big[c_F\mathbf B+\frac{c_S}{2M}\,\mathbf E\times\bp\Big],\qquad \mathbf S=\frac{\bm\sigma}{2},
\label{eq:Hspin}
\end{equation}
so that $d\mathbf S/dt=\bm\omega\times\mathbf S$ with $\bm\omega=-(g/M)[c_F\mathbf B+(c_S/2M)\mathbf E\times\bp]$. This is the nonrelativistic limit of the BMT equation~\cite{Jackson:1998nia,Bargmann:1959gz}. To first order in $\mathbf v$, the Thomas precession is $\tfrac{e}{2M}\mathbf E\times\mathbf v$, since the magnetic force contributes only at order $\mathbf v^2$, and the Larmor precession of the magnetic moment $g_{\rm BMT}e\mathbf S/(2M)$ in the rest-frame field $\mathbf B-\mathbf v\times\mathbf E$ is $-\tfrac{g_{\rm BMT}e}{2M}(\mathbf B-\mathbf v\times\mathbf E)$, so that
\begin{equation}
\bm\omega=-\frac{g_{\rm BMT}\,e}{2M}\,\mathbf B+\frac{(g_{\rm BMT}-1)\,e}{2M}\,\mathbf v\times\mathbf E+\mathcal O(\mathbf v^2).
\label{eq:BMTNR}
\end{equation}
With $e\to g$ and $\bp=M\mathbf v$, Eq.~\eqref{eq:BMTNR} is Eq.~\eqref{eq:Hspin} with $c_F=g_{\rm BMT}/2$ and $c_S=g_{\rm BMT}-1=2c_F-1$, the relation fixed by reparametrization invariance~\cite{Luke:1992cs}. The magnetic coupling is pure Larmor precession, a torque on the moment; the spin-orbit coupling is the Larmor term in the motional field, $2c_F$, minus the Thomas term, $1$. For $\bk=g\mathbf E\,dt$ it turns the spin by $-c_S\bk\times\bp/(2M^2)=\lambda\thW$ with $\lambda=-c_S$, whereas the torque-free kick of kinetic theory keeps only the Thomas term, $\lambda=1$. Rotational diffusion is governed by $D_{ab}=\tfrac12\int dt\,\avg{\omega_a(t)\omega_b(0)}$. With $\int dt\,\avg{gE_i(t)gE_j(0)}=\kappa_E\delta_{ij}$, $\int dt\,\avg{gB_i(t)gB_j(0)}=\kappa_B\delta_{ij}$, $\avg{E_iB_j}=0$, and $\avg{p_dp_f}=MT\delta_{df}$,
\begin{align}
D^{E}_{ab}&=\frac{c_S^2}{8M^4}\,\epsilon_{acd}\epsilon_{bcf}\,\kappa_E\avg{p_dp_f}=\frac{c_S^2\kappa_ET}{4M^3}\,\delta_{ab},\nonumber\\
D^{B}_{ab}&=\frac{c_F^2\kappa_B}{2M^2}\,\delta_{ab},\qquad
\frac{\mathcal D_E}{\mathcal D_B}=\frac{c_S^2\kappa_E}{2c_F^2\kappa_B}\,\frac TM .
\label{eq:DEBapp}
\end{align}
The electric precession is $\propto\mathbf v\times\mathbf E$ with $|\mathbf v|\sim(T/M)^{1/2}$, and its rate carries $\mathbf v^2\sim T/M$; the magnetic precession has no velocity factor. In momentum diffusion the roles are exchanged: the force is $g\mathbf E+\mathbf v\times g\mathbf B$, so that $\kappa=\kappa_E+\tfrac23\avg{\mathbf v^2}\kappa_B$~\cite{Bouttefeux:2020ycy,Bollweg:2025hqd}, with $\avg{\mathbf v^2}=3T/M$ at leading order. Hence $\mathcal D_B=c_F^2\kappa_{\rm mag}/(4MT)$ and $\mathcal D_E=c_S^2(T/M)^2\kappa_E/(4MT)$, which is Eq.~\eqref{eq:Ds12}.


\clearpage
\onecolumngrid
\unitmark{S00}
\setcounter{equation}{0}
\setcounter{figure}{0}
\setcounter{table}{0}
\setcounter{footnote}{0}
\renewcommand{\theequation}{S\arabic{equation}}
\renewcommand{\thefigure}{S\arabic{figure}}
\renewcommand{\thetable}{S\arabic{table}}
\makeatletter\renewcommand{\theHequation}{SM.\arabic{equation}}\renewcommand{\theHtable}{SM.\arabic{table}}\makeatother

\begin{center}
{\large\bfseries Supplemental Material}\\[0.25cm]
{\bfseries Einstein-like relations for spin transport of heavy quarks in the quark-gluon plasma}\\[0.2cm]
Mahesh Srikanth, Sourav Dey, Arpan Das, Hiranmaya Mishra, and Amaresh Jaiswal
\end{center}

This Supplemental Material derives the results quoted in the Letter. Section~S1 fixes the conventions. Section~S2 develops the kinetic theory: it gives the angular momentum of a spinning particle and its M{\o}ller shift, explains why the outgoing particles of a collision emerge displaced when the parton exerts no torque on the spin of the heavy quark (HQ), estimates the displacements $a_3$ and $a_4$, and derives the torque-free kick: a kick without torque about the covariant center transports the spin by Fermi-Walker transport, which integrates to the Wigner rotation of the pure boost, whereas a sudden balance of the angular momentum about the collision point fixes only the first-order angle. Section~S3 derives the spin kick of the Dirac vertex, shows that it is an exact rotation, and splits it into the Thomas term, which is the torque-free kick of Sec.~S2, and the Larmor term; it relates both to the BMT equation and to heavy-quark effective theory (HQET). Section~S4 gives the kick tensors to second order. Section~S5 derives the master equation from the collision term with displaced outgoing particles, Sec.~S6 the joint Fokker--Planck equation by a Taylor expansion of the collision integral, and Sec.~S7 its coefficients, the Einstein relations, and the spin Fokker--Planck equation in an isotropic medium. Section~S8 adds the chromomagnetic channel and derives the Einstein-like relation~\eqref{eq:Ds12}. Section~S9 evaluates every transport coefficient term by term, Sec.~S10 gives the lattice estimates and their theoretical uncertainties, and Sec.~S11 lists the numerical checks. Equations without the prefix S refer to the Letter and its End Matter.


\unitmark{S01}
\section*{S1. Conventions and kinematics}

We use $\eta^{\mu\nu}=\mathrm{diag}(+,-,-,-)$, $\epsilon^{0123}=+1$, $c=k_B=1$, and keep $\hbar$ in the angular momentum. The rest frame of the medium has $t^\mu=(1,\mathbf 0)$. Bold symbols are Euclidean three-vectors, $\mathbf a\cdot\mathbf b=a_ib_i$, and repeated Latin indices are summed; a dot between four-vectors is the Minkowski product. The HQ, of mass $M$, has the distribution $f_Q(x,p,s)$, and the medium parton, of mass $m$, has the distribution $f_l(x,p,s)$. The HQ momenta before and after a collision are $p^\mu=(E_p,\bp)$ and $p'^\mu=p^\mu+k^\mu$, both on shell, with $k^0=E_{p'}-E_p$ and $p\cdot k=-\tfrac12k\cdot k=\mathcal O(k^2)$. The covariant spin $s^\mu$ and the rest-frame spin $\fs$ are related by the boost from the rest frame of the medium,
\begin{equation}
s^0=\frac{\bp\cdot\fs}{M},\qquad \bs=\fs+\frac{\bp\,(\bp\cdot\fs)}{M(E_p+M)},\qquad \fs=\bs-\frac{\bp\,s^0}{E_p+M},
\label{eq:S-map}
\end{equation}
with $p\cdot s=0$ and $s\cdot s=-\fs^2$. In the Wigner representation of spin $\tfrac12$~\cite{Weickgenannt:2020aaf,Bhadury:2020puc,Ekman:2017kxi}, the phase-space measure is $d\Gamma=dP\,dS(p)$ with $dP=d^4p\,\delta(p^2-M^2)/(2\pi\hbar)^3$ and $dS(p)=\sqrt{p^2}/(\sqrt3\pi)\,d^4s\,\delta(s\cdot s+3)\,\delta(p\cdot s)$, so that $\fs^2=3$, $\int dS=2$, and $\int dS\,\fs_i\fs_j=2\delta_{ij}$. In the rest frame $dS=d^2\Omega_{\hat\fs}/(2\pi)$ on the sphere $|\fs|=\sqrt3$, which is invariant under rotations. The density matrix $\rho=\tfrac12(1+\bPol\cdot\bm\sigma)$ corresponds to the Wigner function $\chi(\fs)=1+\bPol\cdot\fs$, whose polarization is $\tfrac12\int dS\,\fs\,\chi=\bPol$. The spin tensor is~\cite{Weickgenannt:2020aaf,Weickgenannt:2021cuo}
\begin{equation}
\Sigma^{\mu\nu}=-\frac1M\,\epsilon^{\mu\nu\alpha\beta}p_\alpha s_\beta,\qquad \Sigma^{\mu\nu}p_\nu=0,
\qquad \Sigma^{ij}=\epsilon^{ijk}\,\frac{E_ps^k-s^0p^k}{M},\qquad \Sigma^{0i}=\frac{(\fs\times\bp)^i}{M} ,
\label{eq:S-SD}
\end{equation}
with $M\to m$ for the parton. The canonical Dirac spinor is
\begin{equation}
u(p,s)=\sqrt{E_p+M}\begin{pmatrix}\chi_s\\ \bm\sigma\cdot\bp\,\chi_s/(E_p+M)\end{pmatrix},\qquad \bar uu=2M ,
\label{eq:S-spinor}
\end{equation}
the boost along $\bp$ of the rest-frame spinor, so that its spin label is the rest-frame spin of Eq.~\eqref{eq:S-map}, $\fs\propto\chi_s^\dagger\bm\sigma\chi_s$. We take the boost $L(p)$ from the rest frame of the medium, in which the medium is isotropic; a spin defined by the boost from another frame differs from $\fs$ by a Wigner rotation~\cite{Jackson:1998nia}.


\unitmark{S02}
\section*{S2. Kinetic theory: displacements and the torque-free kick}

\paragraph{Angular momentum of a particle.} A particle at the space-time point $y$, its covariant (Tulczyjew) center~\cite{tulczyjew1959motion}, with momentum $p$ and spin $s$, carries
\begin{equation}
J^{\mu\nu}=y^\mu p^\nu-y^\nu p^\mu+\tfrac\hbar2\Sigma^{\mu\nu},
\label{eq:S-J}
\end{equation}
with $\Sigma^{\mu\nu}p_\nu=0$, Eq.~\eqref{eq:S-SD}; in this section we keep $\hbar$. For a free particle $J$ is conserved. We split the spin part into its rotational part, $\mathcal J^k=\tfrac12\epsilon^{kij}\tfrac\hbar2\Sigma^{ij}$, and its boost part, $K^i=\tfrac\hbar2\Sigma^{0i}$. From Eqs.~\eqref{eq:S-map} and \eqref{eq:S-SD}, with $E_p/M=1+\bp^2/[M(E_p+M)]$,
\begin{equation}
\bm{\mathcal J}=\frac\hbar2\Big[\fs+\frac{\bp^2\fs-\bp(\bp\cdot\fs)}{M(E_p+M)}\Big],\qquad \mathbf K=\frac\hbar2\,\frac{\fs\times\bp}{M}.
\label{eq:S-JK}
\end{equation}
The boost components of the total angular momentum of any system, $J^{0i}=tP^i-E\,X_E^i$, define its center of energy $X_E$. For a single spinning particle, $J^{0i}=tp^i-E_py^i+K^i$, so that
\begin{equation}
\mathbf x_E=\mathbf y-\frac{\mathbf K}{E_p}=\mathbf y+\frac{\hbar\,\bp\times\fs}{2ME_p}.
\label{eq:S-xE}
\end{equation}
The center of energy coincides with the covariant center $\mathbf y$ whenever $\bp\times\fs=0$, in particular in the particle's rest frame. Otherwise, it is displaced from $\mathbf y$ along $\bp\times\fs$, a displacement known as the M{\o}ller shift~\cite{Moller:1949, Pryce:1948pf, Lorce:2018zpf, Lorce:2021gxs}. As the observer's velocity varies, the center of energy sweeps out the M{\o}ller disk of radius $\sqrt{3}\hbar/(2M)$, approximately $0.13$~fm for a charm quark. The Newton-Wigner position lies between the two centers, at $\mathbf y+\hbar\,\bp\times\fs/[2M(E_p+M)]$.

\paragraph{Displacements in the collision.} In the collision term~\eqref{eq:collision} the incoming HQ and parton meet at $x$, and the outgoing ones emerge at $x+a_3$ and $x+a_4$. 

We first consider a torque-free kinetic description in which the momentum transfer acts at the instantaneous covariant center $y$ of the HQ. Its angular momentum about the initial collision point $x$ then changes by $dJ_x=(y-x)\wedge dp$. Since the displacement of the covariant center is itself first order in the momentum transfer, the integrated moment of the force is of second order, $J_3-J_1=\int (y-x)\wedge dp=\mathcal{O}(k^2)$. Thus, the angular momentum of the HQ about $x$ is conserved to first order in the momentum transfer. Taking $x$ as the origin, we have $J_1=\frac{\hbar}{2}\Sigma_1$ and $J_3=a_3\wedge p_3+\frac{\hbar}{2}\Sigma_3$, where $(a\wedge b)^{\mu\nu}\equiv a^\mu b^\nu-a^\nu b^\mu$. With $a_3^0=0$ in the rest frame of the medium, the boost components of this balance give
%
%
\begin{equation}
\ba_3=\frac{\mathbf K_3-\mathbf K_1}{E_{p_3}}+\mathcal{O}(k^2),\qquad E_{p_3}(\mathbf x_{E,3}-\mathbf x) = -\mathbf K_1 + \mathcal{O}(k^2).
\label{eq:S-a3K}
\end{equation}
Here we have used Eq.~~\eqref{eq:S-xE}, which gives $E_{p_1}(\mathbf{x}_{E,1}-\mathbf{x}) =-\mathbf{K}_1$. The energy moment of the HQ about the collision point is therefore conserved to first order. A momentum transfer that changes the M{\o}ller shift generally induces a displacement of the covariant center. For a slow HQ, this gives $\mathbf{a}_3\simeq \hbar\mathbf{s}\times\mathbf{k}/(2M^2)$, in agreement with the differential derivation below, so that $|\ba_3|\lesssim \sqrt{3}\hbar|\mathbf{k}|/(2M^2) \simeq 0.03$~fm for charm at $|\mathbf{k}|=300$~MeV. For the medium parton, the corresponding first-order expression follows by replacing $M\to m$ and $k\to-k$. To estimate its displacement at finite momentum transfer, we adopt the following prescription:
\begin{equation}
\ba_4\equiv\frac{\mathbf K_4-\mathbf K_2}{E_{p_4}}=\frac{\hbar\,\big(\fs_4\times\bp_4-\fs_2\times\bp_2\big)}{2mE_{p_4}} .
\label{eq:S-a4}
\end{equation}
This prescription reproduces the torque-free displacement to first order in the momentum transfer and provides an estimate of its magnitude for finite kicks. Its precise form is immaterial for the homogeneous transport equation derived in Sec.~S5. It is linear in the parton spin, since $\fs_4$ is a rotation of $\fs_2$, and therefore odd under $\fs_2\to-\fs_2$. Since $|\fs\times\bp|\le\sqrt3|\bp|<\sqrt3E_p$, $|\ba_4|<(\sqrt3\hbar/2m)(1+E_{p_2}/E_{p_4})$: the displacement is of the order of the M{\o}ller radius of the parton, $\hbar/m$, and is not suppressed by its momentum. For thermal kinematics, with the parton spin carried by the Wigner rotation of the pure boost~\eqref{eq:S-Rs}, the median of $|\ba_4|$ is $0.7$--$0.9\,\hbar/m$ and $99\%$ of the values lie below $2.4\,\hbar/m$ (Sec.~S11). For a slow HQ, by contrast, $|\ba_3|$ is suppressed by $|\bk|/M$ relative to its M{\o}ller radius. The displacements are the massive counterpart of the side jump of chiral kinetic theory~\cite{Chen:2015gta}, where Lorentz invariance requires the particles to emerge displaced, and the origin of the nonlocal collision terms of spin kinetic theory~\cite{Weickgenannt:2020aaf,Weickgenannt:2021cuo}. Section~S5 shows that neither enters the evolution of the HQ in a homogeneous medium.

\paragraph{Total conservation does not fix the kick.} For an antisymmetric tensor $X$ define the Pauli-Lubanski projection $\PLp{p}(X)^\mu\equiv-(\hbar M)^{-1}\epsilon^{\mu\nu\rho\sigma}p_\nu X_{\rho\sigma}$. Two properties are needed. (i) $\PLp{p}\big(J(p,s)\big)=s$ for $J$ of Eq.~\eqref{eq:S-J} and $p\cdot s=0$. The orbital part is annihilated, $\epsilon^{\mu\nu\rho\sigma}p_\nu y_\rho p_\sigma=0$, and with $\Sigma_{\rho\sigma}=-\tfrac1M\epsilon_{\rho\sigma\alpha\beta}p^\alpha s^\beta$ and $\epsilon^{\mu\nu\rho\sigma}\epsilon_{\rho\sigma\alpha\beta}=-2(\delta^\mu_\alpha\delta^\nu_\beta-\delta^\mu_\beta\delta^\nu_\alpha)$,
\begin{equation*}
\PLp{p}\big(\tfrac\hbar2\Sigma\big)^\mu=\frac{1}{2M^2}\,\epsilon^{\mu\nu\rho\sigma}\epsilon_{\rho\sigma\alpha\beta}\,p_\nu p^\alpha s^\beta=-\frac{1}{M^2}\big[p^\mu(p\cdot s)-s^\mu p^2\big]=s^\mu .
\end{equation*}
(ii) $\PLp{p}(X)=0$ if and only if $X=a\wedge p$, with $a^\mu=X^{\mu\nu}p_\nu/p^2$. In a collision HQ + parton $\to$ HQ + parton, $p_1+p_2=p_3+p_4$, applying $\PLp{p_3}$ to $J_3=J_1+J_2-J_4$ gives
\begin{equation}
s_3^\mu=-\frac{1}{\hbar M}\,\epsilon^{\mu\nu\rho\sigma}p_{3\nu}\big(J_1+J_2-J_4\big)_{\rho\sigma}.
\label{eq:S-PLtot}
\end{equation}
The orbital part of $J_3$ drops out by (ii), but the right side contains the angular momentum of the outgoing parton, which $\PLp{p_3}$ does not annihilate. Total conservation therefore couples the two particles and does not determine the kick; the absence of torque does, as follows, and so does the amplitude (Sec.~S3).

\paragraph{Infinitesimal torque-free kick.} Let the HQ receive the momentum $dp$, with $p\cdot dp=0$, from a force applied at its covariant center $y$, and let no torque act about $y$. Its angular momentum about a fixed origin then changes by the moment of the force, $dJ=y\wedge dp$. With Eq.~\eqref{eq:S-J},
\begin{equation}
dy\wedge p+\tfrac\hbar2\,d\Sigma=0,
\label{eq:S-FWbal}
\end{equation}
where $dy$ is the shift of the covariant center during the kick. Write $ds=-(s\cdot dp)\,p/M^2+\delta$, where the first term keeps $p\cdot s=0$ and $\delta\cdot p=0$. Then $d\Sigma^{\mu\nu}=-\tfrac1M\epsilon^{\mu\nu\alpha\beta}(dp_\alpha s_\beta+p_\alpha\delta_\beta)$, and by (i) $\PLp{p}(\tfrac\hbar2d\Sigma)=\delta$, since the term with $dp_\alpha s_\beta$ projects to $-\tfrac{1}{M^2}[dp^\mu(p\cdot s)-s^\mu(p\cdot dp)]=0$. Applying $\PLp{p}$ to Eq.~\eqref{eq:S-FWbal} and using (ii) gives $\delta=0$:
\begin{equation}
ds^\mu=-\frac{(s\cdot dp)\,p^\mu}{M^2},\qquad dy^\mu=-\frac{\hbar}{2M^2}\,d\Sigma^{\mu\nu}p_\nu=\frac{\hbar}{2M^3}\,\epsilon^{\mu\nu\alpha\beta}p_\nu\,dp_\alpha\,s_\beta ,
\label{eq:S-FW}
\end{equation}
with $dy\cdot p=0$; the shift $dy\to dy+\alpha\,p$ along the worldline is free. The spin is carried by Fermi-Walker transport, which preserves $s\cdot s$ exactly, and Eq.~\eqref{eq:S-FWbal} then holds to first order in $dp$. In the rest frame of the HQ, $d\mathbf y=\hbar\,\fs\times d\bp/(2M^2)$, and by Eq.~\eqref{eq:S-xE} the center of energy stays in place, $d\mathbf x_E=d\mathbf y+\hbar\,d\bp\times\fs/(2M^2)=0$: the covariant center moves because the M{\o}ller shift changes. In rest-frame variables Eq.~\eqref{eq:S-FW} is the Thomas precession,
\begin{equation*}
d\fs=d\bvt\times\fs,\qquad d\bvt=\frac{d\bp\times\bp}{M(E_p+M)}=\frac{\gamma^2}{\gamma+1}\,d\mathbf v\times\mathbf v,
\end{equation*}
because $d\bp\times\bp=M^2\gamma^2\,d\mathbf v\times\mathbf v$ and $M^2(\gamma+1)=M(E_p+M)$. For $d\bp=\bk$ this is $\thW$. No torque acts on the spin, and the spin turns only because the rest frames of $p$ and $p+dp$ are reached from the medium frame by boosts that do not commute.

\paragraph{Point of application.} Suppose the force acts at $y+d$, with no torque about that point. It then exerts a torque $d\wedge dp$ about the covariant center, and the same steps give
\begin{equation}
  \delta^\mu = {\rm PL}_p(d\wedge dp)^\mu,
  \qquad
  d(s\cdot s)=2s\cdot\delta.
\end{equation}
Preservation of the spin length therefore requires $s\cdot\delta=0$. Consider the family of equal-time position shifts linear in the spin, $\mathbf d=a(E_p)\,\bp\times\fs$, with $d^0=0$. Since $\mathbf d\cdot\bp=0$, the shift is unchanged by the boost to the instantaneous rest frame of the HQ. In this frame, denoting the spatial momentum transfer by $\mathbf q$, we obtain
\begin{equation}
  \boldsymbol{\delta}
  =\frac{2}{\hbar}\,\mathbf d\times\mathbf q,
  \qquad
  s\cdot\delta
  =-\frac{2}{\hbar}\,
  (\fs\times\mathbf d)\cdot\mathbf q.
\end{equation}
For the spin length to be preserved for arbitrary momentum transfers, one must have
$\fs\times\mathbf d=0$. Since $\mathbf d$ is also orthogonal to $\fs$, this requires $\mathbf d=0$. Thus, within this family of positions, the covariant center is uniquely selected by the requirement of spin-length preservation for arbitrary impulses.

Applying the force at the Newton-Wigner position or at the center of energy gives first-order rotation angles $\tfrac12\boldsymbol{\vartheta}_W$ and $(E_p-M)\boldsymbol{\vartheta}_W/(2E_p)$, respectively, accompanied, for generic momentum transfers, by a first-order change in the spin length. A side jump defined with the rest frame of the medium, as in nonlocal collision terms with a frame vector, corresponds to the Newton-Wigner choice. The covariant center is defined by the momentum of the HQ alone, without an external frame, and reproduces the scalar vertex, Eq.~\eqref{eq:S-scalar}.


\paragraph{Wigner rotation of the pure boost.} The Lorentz transformation in the plane of $p$ and $p'$ that takes $p$ into $p'$, the pure boost $B$, acts on a vector orthogonal to $p$ as
\begin{equation}
B\,s=s-\frac{(k\cdot s)\,(p+p')}{M^2+p\cdot p'},
\label{eq:S-Bs}
\end{equation}
for which $p'\cdot Bs=0$ and $Bs\cdot Bs=s\cdot s$ exactly, because $s\cdot(p+p')=k\cdot s$ and $(p+p')^2=2(M^2+p\cdot p')$. With $s=L(p)(0,\fs)$ and $L(p)$ the standard boost from the rest frame of the medium, the rest-frame spin carried by $B$ is
\begin{equation}
\fs'=R\,\fs,\qquad R=L^{-1}(p')\,B\,L(p),
\label{eq:S-Rs}
\end{equation}
the Wigner rotation of the pure boost: the rest-frame spin turns only because the rest frames are reached from the medium frame by standard boosts, which do not compose to $B$. Its angle follows in the spinor representation, in which a four-vector is $P=p^\mu\sigma_\mu=E_p+\bm\sigma\cdot\bp$, with $\bar P=E_p-\bm\sigma\cdot\bp$ and $P\bar P=M^2$, and a Lorentz transformation acts as $P\to APA^\dagger$. The standard boost and the pure boost are
\begin{equation*}
L(p)=\frac{M+P}{\sqrt{2M(E_p+M)}},\qquad B=\frac{M^2+P'\bar P}{M\sqrt{2(M^2+p\cdot p')}},
\end{equation*}
as one checks from $L(p)\,M\,L^\dagger(p)=P$ and $B\,P\,B^\dagger=P'$, using $\bar P'P+\bar PP'=2\,p\cdot p'$. With $L^{-1}(p')=(M+\bar P')/\sqrt{2M(E_{p'}+M)}$ and $P'\bar P+\bar P'P=2(E_pE_{p'}-\bp\cdot\bp')-2i\bm\sigma\cdot(\bk\times\bp)$,
\begin{equation*}
(M+\bar P')\,(M^2+P'\bar P)\,(M+P)=2M^2\big[(E_p+M)(E_{p'}+M)-\bp\cdot\bp'-i\bm\sigma\cdot(\bk\times\bp)\big].
\end{equation*}
This is $\exp(-i\bvt\cdot\bm\sigma/2)$ up to a positive factor: $R$ rotates the spin about $\bk\times\bp$ by the angle
\begin{equation}
\tan\frac{|\bvt|}{2}=\frac{|\bk\times\bp|}{(E_p+M)(E_{p+k}+M)-\bp\cdot(\bp+\bk)} ,
\label{eq:S-angle}
\end{equation}
which is Eq.~\eqref{eq:Wigner}. To first order the denominator is $(E_p+M)^2-\bp^2=2M(E_p+M)$, and $\bvt=\thW$. Since the pure boost from $p'$ to $p$ is $B^{-1}$, the kick is exactly reversible, $R\big(\bvt(\bp',\bp)\big)=R^{-1}\big(\bvt(\bp,\bp')\big)$, and by the midpoint rule (Sec.~S4)
\begin{equation}
\bvt=\Big[1-\frac{\bp\cdot\bk}{2E_p(E_p+M)}\Big]\thW+\mathcal O(k^3),
\label{eq:S-mid}
\end{equation}
the first-order angle evaluated at $\bp+\bk/2$; a direct expansion of Eq.~\eqref{eq:S-angle} gives the same result.

\paragraph{Finite kick.} Integrating Eq.~\eqref{eq:S-FW} along a path $p(\sigma)$ from $p$ to $p'$ gives a rotation of $\fs$. Along the path of the pure boost $B$, a geodesic in velocity space, Fermi-Walker transport carries $s$ into $B\,s$, Eq.~\eqref{eq:S-Bs},\footnote{Along $u(\eta)=\cosh\eta\,u_1+\sinh\eta\,n$, with $n$ the unit vector orthogonal to $u_1$ in the plane of $u_1$ and $u_3$, write $s=\sigma\,n(\eta)+s_\perp$ with $n(\eta)=du/d\eta$ and $s_\perp$ orthogonal to the plane. Fermi-Walker transport gives $ds/d\eta=\sigma\,u(\eta)=\sigma\,dn(\eta)/d\eta$, so $\sigma$ and $s_\perp$ stay constant; at $\cosh\eta=u_1\cdot u_3$ this is the action of $B$.} so that the rest-frame spin is turned by the Wigner rotation~\eqref{eq:S-Rs}, i.e., by the normalized scalar vertex (Sec.~S3). 
For the straight path in momentum space, the integrated Thomas rotation agrees with the geodesic result through $O(k^2)$, with deviations starting at $O(k^3)$ (Sec.~S3). Both prescriptions therefore yield the same Fokker--Planck equation at the order considered. More general paths can introduce differences already at $O(k^2)$. To first order, the integrated displacement of the covariant center of a slow HQ, $\int d\mathbf y\simeq\hbar\,\fs\times\bk/(2M^2)$, agrees with $\ba_3$ of Eq.~\eqref{eq:S-a3K}.
%
%
The angular momentum of the HQ about the collision point $x$, however, is conserved only to first order: during the kick the force acts at the displaced center, and $J$ changes by $\int(y-x)\wedge dp=\mathcal O(k^2)$.

\paragraph{Sudden balance.} If one instead imposes $J_1=J_3$ about the collision point for the whole kick, with the incoming HQ at $x$ and the outgoing one displaced by $a_3$, i.e.,
\begin{equation}
\tfrac\hbar2\Sigma_1=a_3\wedge p_3+\tfrac\hbar2\Sigma_3,
\label{eq:S-sudden}
\end{equation}
the projection $\PLp{p_3}$ annihilates $a_3\wedge p_3$ and gives the unique solution
\begin{equation}
s_3^\mu=\frac{(p_1\cdot p_3)\,s_1^\mu-(k\cdot s_1)\,p_1^\mu}{M^2},\qquad
a_3^\mu=\frac{\hbar}{2M^2}\,\Sigma_1^{\mu\nu}p_{3\nu}=-\frac{\hbar}{2M^3}\,\epsilon^{\mu\nu\alpha\beta}k_\nu p_{1\alpha}s_{1\beta},
\label{eq:S-PL}
\end{equation}
with $k=p_3-p_1$, $p_3\cdot s_1=k\cdot s_1$, and $a_3\cdot p_3=0$. The bivector $a_3\wedge p_3$ is unchanged by $a_3\to a_3+\alpha\,p_3$; the choice $\alpha=-a_3^0/E_{p_3}$ makes $a_3^0=0$ in the rest frame of the medium and gives, from the boost components of Eq.~\eqref{eq:S-sudden},
\begin{equation}
\ba_3=\frac{\mathbf K_3-\mathbf K_1}{E_{p_3}}=\frac{\hbar}{2ME_{p_3}}\big(\fs_3\times\bp_3-\fs_1\times\bp_1\big)\simeq\frac{\hbar\,\fs_1\times\bk}{2M^2},
\label{eq:S-a3}
\end{equation}
which agrees with the integrated displacement of Eq.~\eqref{eq:S-FW} and with Eq.~\eqref{eq:S-a3K} to first order in the momentum transfer. Beyond this order, the sudden-balance prescription violates the fixed-spin-length constraint. Returning to the choice $a_3\cdot p_3=0$ of Eq.~\eqref{eq:S-PL}, we evaluate the invariant $J_{\mu\nu}J^{\mu\nu}$. The invariant $J_{\mu\nu}J^{\mu\nu}$ of the HQ about the collision point is $\tfrac{\hbar^2}2|\fs_1|^2$ before the collision and $\tfrac{\hbar^2}2|\fs_3|^2+2M^2a_3\cdot a_3$ after it, so the magnitude of the spin changes after collision.
The solution~\eqref{eq:S-PL} is a linear map of the rest-frame spin, $\fs_3=\Lambda\fs_1$, with the unique polar decomposition
\begin{equation}
\Lambda=R\,U,\qquad R=L^{-1}(p_3)\,B\,L(p_1),\qquad U=1+(\gamma_r-1)\big(1-\hat{\mathbf n}\hat{\mathbf n}^{\T}\big)=1+\frac{|\tilde\bk|^2\,1-\tilde\bk\tilde\bk^{\T}}{2M^2}+\mathcal O(k^3),
\label{eq:S-WS}
\end{equation}
where $\gamma_r=p_1\cdot p_3/M^2$ and $\hat{\mathbf n}$ are the relative Lorentz factor and the direction of the relative velocity in the rest frame of the incoming HQ, and $\tilde\bk=\bk-\bp(\bp\cdot\bk)/[E_p(E_p+M)]$. In that frame Eq.~\eqref{eq:S-PL} gives $s_3=(\gamma_rv_r\,\hat{\mathbf n}\cdot\fs_1,\gamma_r\fs_1)$, whose rest-frame form reached by $B$ is $U\fs_1$; the two rest frames of the outgoing HQ differ by $R$. Hence
\begin{equation}
|\fs_3|^2-|\fs_1|^2=\fs_1^{\T}(U^2-1)\fs_1=\frac{|\tilde\bk\times\fs_1|^2}{M^2}+\mathcal O(k^3).
\label{eq:S-strain2}
\end{equation}
The rotation $R$ describes Fermi--Walker transport along the
geodesic, whereas the strain $U-1$ represents a spurious,
norm-changing contribution arising at $\mathcal O(k^2)$.
Although parametrically larger than the quadratic rotational
contribution, $\sim|\thW\times\fs|^2$, by a factor
$\sim4M^2/\bp^2\sim4M/(3T)$, the strain cancels upon consistently
accounting for the displacement of the covariant center during
the momentum transfer because it is not part of any physical kick \footnote{The sudden-balance prescription $J_3=J_1$ gives
$s_3^{\rm sud}=\PLp{p_3}(J_1)$, or
$\fs_3^{\rm sud}=RU\fs_1$. For Fermi--Walker transport along
the geodesic, $J_3=J_1+\mathcal M$, where
$\mathcal M=\int(y-x)\wedge dp
=\tfrac12a_3\wedge k+\mathcal O(k^3)$, with $x=y_1$.
Consequently, $s_3^{\rm FW}=s_3^{\rm sud}
+\PLp{p_3}(\mathcal M)$. In rest-frame variables,
\[
\begin{aligned}
\fs_3^{\rm FW}
&=RU\fs_1+\frac{1}{\hbar}\mathbf a_3\times\tilde\bk
+\mathcal O(k^3)\\
&=R\fs_1+\underbrace{(U-1)\fs_1}_{\rm strain}
-\underbrace{(U-1)\fs_1}_{\rm force~moment}
+\mathcal O(k^3)\\
&=R\fs_1+\mathcal O(k^3),
\end{aligned}
\]
where we used $\mathbf a_3=\hbar\fs_1\times\tilde\bk/(2M^2)
+\mathcal O(k^2)$ in the incoming HQ rest frame.
Thus, the projected moment precisely cancels the strain,
restoring the fixed-spin-length constraint.}.

To see this, consider the angular momentum about an arbitrary
fixed point $x$. Along the geodesic, the displacement of the
covariant center is linear in the momentum transfer to leading
order. The midpoint rule therefore gives
\begin{equation}
\begin{aligned}
J_3(x)-J_1(x)
&=\int_{p_1}^{p_3}(y-x)\wedge dp \\
&=\left(\frac{y_1+y_3}{2}-x\right)\wedge k
+\mathcal O(k^3).
\end{aligned}
\label{eq:S-moment}
\end{equation}
Choosing $x=(y_1+y_3)/2$, with $a=y_3-y_1$, angular-momentum
balance through second order becomes
\begin{equation}
\frac{\hbar}{2}\Sigma_1-\frac12a\wedge p_1
=\frac{\hbar}{2}\Sigma_3+\frac12a\wedge p_3
+\mathcal O(k^3).
\label{eq:S-midpoint}
\end{equation}
Applying $\PLp{p_3}$ and using
$\PLp{p_3}(a\wedge p_3)=0$, we obtain
\begin{equation}
s_3^{\rm FW}=s_3^{\rm sud}
+\frac12\PLp{p_3}(a\wedge k)+\mathcal O(k^3),
\label{eq:S-PL-corrected}
\end{equation}
where $s_3^{\rm sud}$ denotes the solution of
Eq.~\eqref{eq:S-PL}. In the incoming HQ rest frame,
$\mathbf a=\hbar\,\fs_1\times\tilde\bk/(2M^2)
+\mathcal O(k^2)$, so that
\begin{equation}
\begin{aligned}
\fs_3^{\rm FW}
&=RU\fs_1+\frac{1}{\hbar}\mathbf a\times\tilde\bk
+\mathcal O(k^3)\\
&=RU\fs_1-
\frac{|\tilde\bk|^2\,1-\tilde\bk\tilde\bk^{\T}}
{2M^2}\fs_1+\mathcal O(k^3)\\
&=R\fs_1+\mathcal O(k^3).
\end{aligned}
\label{eq:S-strain-cancellation}
\end{equation}
Thus, the norm-changing strain cancels identically through
second order, leaving the pure Wigner rotation,
\begin{equation}
|\fs_3^{\rm FW}|^2-|\fs_1|^2=\mathcal O(k^3).
\label{eq:S-norm-restored}
\end{equation}
The midpoint choice makes this cancellation explicit, while
the resulting intrinsic spin remains independent of the
reference point $x$. Such transformation of the final spin state $\fs_3$ of the HQ from the initial spin $\fs_1$ via purely Wigner Rotation, which is also consistent with the on-shell norm preserving constrain $\delta(s^{2}-3)$ in the spin measure $d\Gamma$ appears in the collision kernel of the Boltzman equation Eq.~\eqref{eq:S-coll}.  
\paragraph{Light partons.} For a medium parton with $m\lesssim T$, a thermal momentum transfer $|\mathbf{k}|\sim T$ need not be small compared with its mass. Consequently, the expansion in $|\mathbf{k}|/m$ is uncontrolled, and Eq.~\eqref{eq:S-a4} serves as a prescription for estimating the spatial displacement. The parton spins are summed over in the transition rate. In a homogeneous medium, the parton displacement drops out exactly from the collision integral, independently of its magnitude or microscopic origin (Sec.~S5).


\unitmark{S03}
\section*{S3. Spin kick from the Dirac vertex}

\paragraph{Amplitude.} A $t$-channel exchange between the HQ and a medium parton with color current $J_b^\nu$ has the amplitude $\mathcal M=\bar u(p',s')\gamma^\mu t^au(p,s)\,D^{ab}_{\mu\nu}(k)\,J_b^\nu$. In Coulomb gauge the longitudinal (temporal) exchange $D_{00}$ carries the momentum transfer at leading order in $1/M$, because the spatial components of the HQ current are suppressed by $v$ or $|\bk|/M$, Eq.~\eqref{eq:S-spatial} below~\cite{Casalderrey-Solana:2006rq,Caron-Huot:2009uh}. The transverse exchange carries the chromomagnetic field, which dominates the relaxation of the spin and is treated as a separate channel (Sec.~S8). For the temporal exchange the HQ spin enters only through $V_{s's}=\bar u(p',s')\gamma^0u(p,s)$, and $\mathcal M_{s's}=V_{s's}\,\mathcal F$ with $\mathcal F$ independent of the HQ spin. With Eq.~\eqref{eq:S-spinor} and $\sigma^i\sigma^j=\delta^{ij}+i\epsilon^{ijl}\sigma^l$,
\begin{equation}
V_{s's}=u^\dagger(p',s')u(p,s)=\frac{\chi'^\dagger\big[a+i\bm\sigma\cdot(\bp'\times\bp)\big]\chi}{\sqrt{(E_p+M)(E_{p'}+M)}},\qquad a\equiv(E_p+M)(E_{p'}+M)+\bp\cdot\bp'>0 .
\label{eq:S-V}
\end{equation}
Since $a+i\bm\sigma\cdot\mathbf b=(a^2+\mathbf b^2)^{1/2}\exp(i\bm\sigma\cdot\hat{\mathbf b}\,\phi)$ with $\tan\phi=|\mathbf b|/a$, this is Eq.~\eqref{eq:Dirac} with
\begin{equation}
\bvt=2\arctan\frac{|\bp\times\bp'|}{a}\;\frac{\bp\times\bp'}{|\bp\times\bp'|},\qquad N=\Big[\frac{a^2+|\bp\times\bp'|^2}{(E_p+M)(E_{p'}+M)}\Big]^{1/2}.
\label{eq:S-thetaD}
\end{equation}
The matrix $e^{-i\bm\sigma\cdot\bvt/2}$ is unitary, $e^{i\bm\sigma\cdot\bvt/2}\sigma_ie^{-i\bm\sigma\cdot\bvt/2}=R_{ij}(\bvt)\sigma_j$, so a HQ with $\rho=\tfrac12(1+\bPol\cdot\bm\sigma)$ leaves with $\bPol'=R(\bvt)\bPol$, and $\fs'=R(\bvt)\fs$ for the Wigner function. The rate, $|\mathcal F|^2N^2$, does not depend on the HQ spin, $|\fs'|=|\fs|$ exactly, and $\bvt(\bp',\bp)=-\bvt(\bp,\bp')$: the kick is reversible. The amplitude conserves the total angular momentum of the HQ and the parton; the angular momentum of the HQ alone is not conserved, because the parton exerts a torque on its magnetic moment (below).

\paragraph{Both potentials.} For an exchange with both the scalar potential $\tilde A^0$ and the vector potential $\tilde{\mathbf A}$, and fields $\tilde{\mathbf E}=-i(\bk\tilde A^0-k^0\tilde{\mathbf A})$ and $\tilde{\mathbf B}=i\,\bk\times\tilde{\mathbf A}$ for potentials $\propto e^{-ik\cdot x}$, the same algebra gives
\begin{equation}
\bar u(p')\gamma^\mu u(p)\,\tilde A_\mu=\frac{\chi'^\dagger\big[\alpha'-\bm\sigma\cdot\bm\beta'\big]\chi}{\sqrt{(E_p+M)(E_{p'}+M)}},\qquad
\bm\beta'=\tilde{\mathbf E}\times\bp+(E_p+M)\,\tilde{\mathbf B}=(E_p+M)\Big[\tilde{\mathbf B}-\frac{E_p}{E_p+M}\,\mathbf v\times\tilde{\mathbf E}\Big],
\label{eq:S-field}
\end{equation}
with $\alpha'=\tilde A^0a-(E_p+M)\,\bp'\cdot\tilde{\mathbf A}-(E_{p'}+M)\,\bp\cdot\tilde{\mathbf A}$ independent of the spin. The spin couples only to the fields, so the spin-dependent part is gauge invariant, and $\bm\beta'$ is the combination of the BMT equation for $g=2$: the magnetic field and the motional field $-\mathbf v\times\tilde{\mathbf E}$ weighted by $\gamma/(\gamma+1)$. For $\tilde{\mathbf B}=0$ the vector potential is parallel to $\bk$ and can be removed by a gauge transformation, so that Eq.~\eqref{eq:S-V} applies with $\tilde{\mathbf E}=-i\bk\tilde A^0$: Eq.~\eqref{eq:Dirac} is the exact rotation for every exchange without chromomagnetic field, in particular for the longitudinal exchange in Coulomb gauge. We checked Eq.~\eqref{eq:S-field}, and the invariance of the vertex under $\tilde A_\mu\to\tilde A_\mu+k_\mu\Lambda$, numerically for random momenta and complex potentials.

\paragraph{Expansion.} With $\bp'=\bp+\bk$, $a=2E_p(E_p+M)+(2E_p+M)(\bp\cdot\bk)/E_p+\mathcal O(k^2)$, so that
\begin{equation}
\bvt_1=\frac{\bp\times\bk}{E_p(E_p+M)}=-\frac{M}{E_p}\,\thW,\qquad
\bvt_2=\frac{(2E_p+M)(\bp\cdot\bk)}{2E_p^3(E_p+M)^2}\,\bk\times\bp=\tfrac12(\bk\cdot\partial_{\bp})\bvt_1 ,
\label{eq:S-D12}
\end{equation}
with $\thW=\bk\times\bp/[M(E_p+M)]$, i.e., $\lambda_D=-M/E_p$, and in the notation of End Matter~A $c_p=-1/[E_p(E_p+M)]$ and $e_p=(2E_p+M)/[4E_p^3(E_p+M)^2]$. The second-order angle follows from the first by the midpoint rule, as it must for a reversible kick (Sec.~S4). In terms of the deflection $\bm\phi=\bp\times\bk/\bp^2$ of the momentum, $\bvt_1=(1-M/E_p)\bm\phi$: the spin turns about the same axis as the momentum, by the fraction $1-M/E_p\simeq v^2/2$ of the deflection angle.

\paragraph{Thomas and Larmor terms.} The Gordon decomposition of the vector current,
\begin{equation}
\bar u(p')\gamma^\mu u(p)=\frac{1}{2M}\,\bar u(p')\big[(p+p')^\mu+i\sigma^{\mu\nu}k_\nu\big]u(p),
\label{eq:S-Gordon}
\end{equation}
splits $V$ into a convection part, $(E_p+E_{p'})\bar u'u/(2M)$, and a magnetization part, $i\bar u'\sigma^{0\nu}k_\nu u/(2M)$. The scalar vertex is
\begin{equation}
\bar u(p')u(p)=\frac{\chi'^\dagger\big[(E_p+M)(E_{p'}+M)-\bp\cdot\bp'-i\bm\sigma\cdot(\bp'\times\bp)\big]\chi}{\sqrt{(E_p+M)(E_{p'}+M)}},
\label{eq:S-scalar}
\end{equation}
a rotation about $\bk\times\bp$ by the angle of Eq.~\eqref{eq:S-angle}. It is therefore the Wigner rotation~\eqref{eq:S-Rs} of the pure boost, exactly and at finite $k$, and it is the kick of a Lorentz-scalar coupling, which has no magnetic moment: the torque-free kick of kinetic theory, Sec.~S2, is the convection part of the Dirac vertex. To first order the convection part contributes $\lambda_{\rm conv}=+1$, and the magnetization part $\lambda_{\rm mag}=-(E_p+M)/E_p$, which add to $\lambda_D=-M/E_p$, Eq.~\eqref{eq:lamD}. The magnetization term is the Larmor precession of the magnetic moment in the motional field, as the BMT equation shows.

\paragraph{BMT equation.} The rest-frame spin of a particle with charge $e$, mass $M$, and gyromagnetic ratio $g$ in the fields $\mathbf E$ and $\mathbf B$ obeys the Bargmann-Michel-Telegdi (BMT) equation~\cite{Jackson:1998nia,Bargmann:1959gz}
\begin{equation}
\frac{d\fs}{dt}=\frac{e}{M}\,\fs\times\Big[\Big(\frac g2-1+\frac1\gamma\Big)\mathbf B-\Big(\frac g2-1\Big)\frac{\gamma}{\gamma+1}(\mathbf v\cdot\mathbf B)\,\mathbf v-\Big(\frac g2-\frac{\gamma}{\gamma+1}\Big)\mathbf v\times\mathbf E\Big],
\label{eq:S-BMT}
\end{equation}
with $\gamma=E_p/M$. Its angular velocity splits exactly into two parts,
\begin{equation}
\frac{d\fs}{dt}=\big(\bOm_T+\bOm_L\big)\times\fs,\qquad
\bOm_T=\frac{\gamma^2}{\gamma+1}\,\mathbf a\times\mathbf v,\qquad
\bOm_L=-\frac{ge}{2M\gamma}\,\mathbf B',
\label{eq:S-TL}
\end{equation}
where $\mathbf a=(e/\gamma M)[\mathbf E+\mathbf v\times\mathbf B-\mathbf v(\mathbf v\cdot\mathbf E)]$ is the acceleration produced by the Lorentz force and $\mathbf B'=\gamma(\mathbf B-\mathbf v\times\mathbf E)-\gamma^2\mathbf v(\mathbf v\cdot\mathbf B)/(\gamma+1)$ is the magnetic field in the rest frame. $\bOm_T$ is the Thomas precession of Sec.~S2. It does not depend on $g$ and arises from the acceleration alone, because the rest frame is reached by boosts that do not commute. $\bOm_L$ is the Larmor precession of the magnetic moment $ge\mathbf S/(2M)$, with $\mathbf S=\fs/2$ in the units of Sec.~S1, in the rest-frame field, slowed by time dilation: it is the torque. For a chromoelectric kick, $\mathbf B=0$ and $\bk=e\mathbf E\,\delta t$, the first-order solution is $\delta\fs=\lambda\,\thW\times\fs$ with $\lambda=1-g(E_p+M)/(2E_p)$. The $1$ is $\bOm_T$; the term proportional to $g$ is $\bOm_L$ in the motional field $-\mathbf v\times\mathbf E$, i.e., the spin-orbit coupling. For $g=2$ this is $\lambda_D$, Eq.~\eqref{eq:lamD}, with the Larmor term equal to the magnetization part of Eq.~\eqref{eq:S-Gordon}. The Larmor term is the extension of the kinetic kick to a spin with a magnetic moment, $g\neq0$: its electric part, in $-\mathbf v\times\mathbf E$, is contained in the Dirac vertex, and its magnetic part, in $\mathbf B$, is the chromomagnetic channel of Sec.~S8.

\paragraph{Thomas term and Fermi-Walker transport.} In covariant form, with $u=p/M$ and the proper time $\tau$, Eq.~\eqref{eq:S-BMT} reads
\begin{equation}
\frac{ds^\mu}{d\tau}=\frac{ge}{2M}\Big[F^{\mu\nu}s_\nu-u^\mu\,u_\alpha F^{\alpha\nu}s_\nu\Big]-u^\mu\,s_\nu\frac{du^\nu}{d\tau},
\label{eq:S-BMTcov}
\end{equation}
which preserves $u\cdot s=0$. For $g=0$ only the last term remains, $ds^\mu/d\tau=-u^\mu\,(s\cdot du/d\tau)$: the Fermi-Walker transport of the spin, i.e., its transport without torque, Eq.~\eqref{eq:S-FW}. Along the path of the pure boost $B$ from $p$ to $p'$, a geodesic in velocity space, it carries $s$ into $B\,s$, Eq.~\eqref{eq:S-Bs}. The Thomas term is therefore the Fermi-Walker transport of the spin along the geodesic in velocity space from $p$ to $p'$, i.e., the BMT equation with $g=0$ integrated over the collision, and its rest-frame form, Eq.~\eqref{eq:S-Rs}, is the integrated Thomas precession. For $g=2$ the two last terms of Eq.~\eqref{eq:S-BMTcov} cancel, $ds^\mu/d\tau=(e/M)F^{\mu\nu}s_\nu$, and the spin is turned by the same Lorentz transformation as the velocity, $du^\mu/d\tau=(e/M)F^{\mu\nu}u_\nu$.

At finite $k$ we checked numerically that Eq.~\eqref{eq:S-BMT} with $g=2$ and $\mathbf B=0$, integrated for a constant force along the straight path from $\bp$ to $\bp+\bk$, reproduces the exact angle~\eqref{eq:S-thetaD}. With $g=0$, the Thomas precession, $d\bvt=d\bp\times\bp/[M(E_p+M)]$, integrated along the geodesic of the pure boost, reproduces Eq.~\eqref{eq:S-angle} exactly, as the Fermi-Walker argument requires. For the straight path in momentum space, the integrated Thomas rotation agrees with the geodesic result through $O(k^2)$ and differs at $O(k^3)$, beyond the accuracy of the Fokker--Planck expansion.
%

\paragraph{Comparison of the kicks.} The field $\mathbf E$ in which the moment precesses is the color field of the medium parton in the $t$-channel exchange, so the Larmor term is a torque exerted by the parton on the HQ spin, which transfers angular momentum between the HQ and the parton; it is absent from the kinetic description of Sec.~S2 by construction. Table~\ref{tab:compare} compares the kicks. All are reversible rotations, $\bvt_1=\lambda\thW$ with the second-order angle fixed by the midpoint rule, and share the tensor structure of Eqs.~\eqref{eq:S-Hk}--\eqref{eq:S-Ecompk} with $c_p=\lambda/[M(E_p+M)]$. The spin blocks of the transport coefficients are quadratic in $c_p$, and the mixed momentum-spin block is linear in it (Sec.~S7). The same split between a scalar coupling, with the Thomas term alone, and a vector coupling, with the Thomas and Larmor terms, underlies the spin-orbit potentials of heavy quarkonium and the Gromes relation~\cite{Eichten:1980mw, Gromes:1984ma}, the potential-model counterpart of $c_S=2c_F-1$.

\begin{table}[!htb]
\caption{First-order coefficient $\lambda$ of the spin kick, $\bvt_1=\lambda\thW$, and its origin. Thomas: precession from the acceleration of the HQ, i.e., the Thomas-Wigner rotation of its rest frame; Larmor: precession of the magnetic moment in the motional field of the medium partons.}
\label{tab:compare}
\renewcommand{\arraystretch}{1.4}\setlength{\tabcolsep}{9pt}
\begin{tabular}{lcccc}
\toprule
kick & Thomas & Larmor & $\lambda$ & $\lambda$ for $E_p\simeq M$\\
\midrule
torque-free (kinetic theory, scalar vertex, Fermi-Walker) & $1$ & $0$ & $1$ & $1$\\
BMT, gyromagnetic ratio $g$ & $1$ & $-\tfrac{g(E_p+M)}{2E_p}$ & $1-\tfrac{g(E_p+M)}{2E_p}$ & $1-g$\\
Dirac vertex ($g=2$) & $1$ & $-\tfrac{E_p+M}{E_p}$ & $-\tfrac{M}{E_p}$ & $-1$\\
HQET, static limit & $1$ & $-2c_F$ & $1-2c_F=-c_S$ & $-c_S$\\
\bottomrule
\end{tabular}
\end{table}

\paragraph{Heavy-quark effective theory.} In the effective theory the chromomagnetic operator has the coefficient $c_F$ and the spin-orbit operator the coefficient $c_S$; reparametrization invariance fixes $c_S=2c_F-1$~\cite{Luke:1992cs,Manohar:1997qy}. An anomalous moment $\kappa$, i.e., a Pauli term $i\kappa\sigma^{\mu\nu}k_\nu/2M$ added to the vertex, gives $g=2(1+\kappa)=2c_F$ and $c_S=1+2\kappa=2c_F-1$. For a chromoelectric kick, $\bk=dt\,g_s\mathbf E$, the spin-orbit term turns the spin of a slow HQ by $-c_S\thW$, which is the BMT result at $E_p\to M$ with $g=2c_F$. At tree level $c_F=c_S=1$; radiative corrections change $\lambda^2=c_S^2$ by $\mathcal O(\alpha_s)$ in the static limit.

\paragraph{Spatial couplings.} For $E_p,E_{p'}\simeq M$, the spatial current is
\begin{equation}
\bar u(p',s')\gamma^iu(p,s)=\chi'^\dagger\big[(\bp+\bp')^i+i(\bm\sigma\times\bk)^i\big]\chi\,\big[1+\mathcal O(\bp^2/M^2)\big],
\label{eq:S-spatial}
\end{equation}
to be compared with $V\simeq2M$. The convection current, $(\bp+\bp')/2M$, is of order $v$; the spin term, $\bm\sigma\times\bk/2M$, of order $|\bk|/M$, is the chromomagnetic coupling $-g\bm\sigma\cdot\mathbf B/(2M)$ with $c_F=1$ at tree level, the $\tilde{\mathbf B}$ term of Eq.~\eqref{eq:S-field}. For the momentum transfer it is subleading; for the spin it is the leading coupling, the chromomagnetic channel of Sec.~S8.


\unitmark{S04}
\section*{S4. Kick tensors to second order}

\paragraph{Midpoint rule.} Consider a kick that turns the rest-frame spin by a rotation, $\fs\to R\big(\bvt(\bp,\bp+\bk)\big)\fs$, with $\bvt=\bvt_1+\bvt_2+\mathcal O(k^3)$, $\bvt_1=c_p\,\bk\times\bp$, and $c_p$ a function of $|\bp|$: $c_p=1/[M(E_p+M)]$ for the torque-free kick and $c_p=-1/[E_p(E_p+M)]$ for the Dirac vertex. The angle is an axial vector built from $\bp$ and $\bk$, so by rotation invariance and parity it is proportional to $\bk\times\bp$ at every order. Reversibility, $R\big(\bvt(\bp+\bk,\bp)\big)=R^{-1}\big(\bvt(\bp,\bp+\bk)\big)$, which both kicks satisfy exactly (Secs.~S2 and S3), requires $\bvt(\bp+\bk,-\bk)=-\bvt(\bp,\bk)$. With $\bvt_1(\bp+\bk,-\bk)=-c_{p+k}\,\bk\times\bp=-\big[c_p+(\bk\cdot\partial_{\bp})c_p\big]\bk\times\bp+\mathcal O(k^3)$ and $\bvt_2(\bp+\bk,-\bk)=\bvt_2(\bp,\bk)+\mathcal O(k^3)$, this gives the midpoint rule
\begin{equation}
\bvt_2=\tfrac12(\bk\cdot\partial_{\bp})\bvt_1=2e_p\,(\bp\cdot\bk)\,\bk\times\bp,\qquad e_p=\frac{1}{4|\bp|}\,\frac{dc_p}{d|\bp|}:
\label{eq:S-midpoint}
\end{equation}
the second-order angle is the first-order one at the midpoint momentum $\bp+\bk/2$. For the torque-free kick, $dc_p/d|\bp|=-|\bp|/[ME_p(E_p+M)^2]$ gives Eq.~\eqref{eq:S-mid} and $e_p=-1/[4ME_p(E_p+M)^2]$; for the Dirac vertex it gives Eq.~\eqref{eq:S-D12} and $e_p=(2E_p+M)/[4E_p^3(E_p+M)^2]$.

\paragraph{The tensors $H$ and $E$.} The finite rotation is $R(\bvt)\fs=\fs+\bvt\times\fs+\tfrac12\bvt\times(\bvt\times\fs)+\mathcal O(\vartheta^3)$, so
\begin{equation}
\delta\fs=(\bvt_1+\bvt_2)\times\fs+\tfrac12\bvt_1\times(\bvt_1\times\fs)+\mathcal O(k^3)=(H\bk)+(E^{\rm rot}\bk\bk)+(E^{\rm comp}\bk\bk)+\mathcal O(k^3),
\label{eq:S-dsHE}
\end{equation}
with $(H\bk)_i=H_{ia}k_a$ and $(E\bk\bk)_i=E_{iab}k_ak_b$. With $(\bk\times\bp)\times\fs=\bp\,(\bk\cdot\fs)-\bk\,(\bp\cdot\fs)$ and $(\bk\times\bp)\times[(\bk\times\bp)\times\fs]=(\bk\times\bp)[(\bk\times\bp)\cdot\fs]-|\bk\times\bp|^2\fs$,
\begin{align}
(H\bk)_i&=(\bvt_1\times\fs)_i=c_p\big[p_i(\bk\cdot\fs)-k_i(\bp\cdot\fs)\big],\label{eq:S-Hk}\\
(E^{\rm rot}\bk\bk)_i&=(\bvt_2\times\fs)_i=2e_p(\bp\cdot\bk)\big[p_i(\bk\cdot\fs)-k_i(\bp\cdot\fs)\big],\label{eq:S-Erotk}\\
(E^{\rm comp}\bk\bk)_i&=\tfrac12\big[\bvt_1\times(\bvt_1\times\fs)\big]_i=\frac{c_p^2}{2}\Big[(\bk\times\bp)_i\,\big((\bk\times\bp)\cdot\fs\big)-|\bk\times\bp|^2\fs_i\Big],\label{eq:S-Ecompk}
\end{align}
which give Eqs.~\eqref{eq:H}--\eqref{eq:Ecomp}. The length is conserved to second order,
\begin{equation*}
|\fs+\delta\fs|^2=\fs^2+2\fs_m\big(H_{mi}k_i+E_{mij}k_ik_j\big)+H_{mi}H_{mj}k_ik_j+\mathcal O(k^3)=\fs^2+\mathcal O(k^3),
\end{equation*}
because $\fs_mH_{mi}=0$, $\fs_mE^{\rm rot}_{mij}=0$, and $2\fs_mE^{\rm comp}_{mij}+H_{mi}H_{mj}=0$. The second-order term is split because the two parts enter the transport coefficients differently (Secs.~S6 and S7): $E^{\rm rot}$ is the second-order part of the angle and averages to zero in an isotropic medium; $E^{\rm comp}$ is the second-order term of the finite rotation, fixed by $c_p$ alone, and keeps $|\fs|$ constant. In the nonrelativistic limit $E_p\to M$, with $c_p\to\lambda/(2M^2)$,
\begin{align}
H_{mi}&\simeq\frac{\lambda}{2M^2}\big[p_m\fs_i-\delta_{mi}(\bp\cdot\fs)\big],\nonumber\\
E^{\rm comp}_{mij}&\simeq\frac{\lambda^2}{16M^4}\big[p_m(p_i\fs_j+p_j\fs_i)-2\delta_{ij}p_m(\bp\cdot\fs)+(\bp\cdot\fs)(\delta_{mi}p_j+\delta_{mj}p_i)-\bp^2(\delta_{mi}\fs_j+\delta_{mj}\fs_i)\big],
\label{eq:S-NR}
\end{align}
and $e_p\to-1/(16M^4)$ for the torque-free kick and $e_p\to3/(16M^4)$ for the Dirac vertex.


\unitmark{S05}
\section*{S5. From the Boltzmann equation to the master equation}

\paragraph{Collision term.} The Wigner function of the HQ obeys $p\cdot\partial f_Q=C[f_Q]$ with the collision term~\eqref{eq:collision},
\begin{equation}
C[f_Q]=\int d\Gamma_2\,d\Gamma_3\,d\Gamma_4\,\mathcal W\,\Big[f_Q(x+a_3,p_3,s_3)\,f_l(x+a_4,p_4,s_4)-f_Q(x,p_1,s_1)\,f_l(x,p_2,s_2)\Big],
\label{eq:S-coll}
\end{equation}
where $(p_1,s_1)\equiv(p,s)$, labels 1 and 3 (2 and 4) refer to the HQ (to a medium parton of mass $m$ with distribution $f_l$), and every particle carries the phase-space measure $d\Gamma=dP\,dS(p)$ of Sec.~S1, with $dP=d^3p/[2E_p(2\pi\hbar)^3]$. The displacements $a_3$ and $a_4$ of Sec.~S2, with $a_3^0=a_4^0=0$ in the rest frame of the medium, are the positions of the outgoing particles of the direct collision relative to the collision point, i.e., of the incoming particles of the inverse collision that feeds the gain term. The medium is unpolarized, $f_l(x,p,s)=f_l(x,p)$, and varies over a length $L$; in global equilibrium at rest it is homogeneous, $f_l=e^{-E_p/T}$.

\paragraph{Transition rate.} The HQ spin enters the transition rate through the amplitude: the vertex turns the rest-frame spin by $R\big(\bvt(\bp_1,\bp_3)\big)$, Eq.~\eqref{eq:S-Rs} for the torque-free kick or Eq.~\eqref{eq:Dirac} for the Dirac vertex, and the rate does not depend on the HQ spin otherwise. Summing over the final parton spin and over the initial one, on which $f_l$ does not depend, gives the factor $g_l=\int dS=2$ and the spin-averaged squared amplitude $\overline{|\mathcal M|^2}$, so that for any $\Phi$ that does not depend on the parton spins
\begin{equation}
\int d\Gamma_2\,d\Gamma_4\,\mathcal W\,\Phi(p_2,p_4)=g_l\int dP_2\,dP_4\,\overline{W}\,\delta_S(s_3,Rs_1)\,\Phi(p_2,p_4),\qquad
\overline{W}=(2\pi\hbar)^4\delta^4(p_1+p_2-p_3-p_4)\,\overline{|\mathcal M|^2}(z_1,p_2;p_3,p_4),
\label{eq:S-rate}
\end{equation}
where $z=(\bp,\fs)$ labels the HQ state, $R=R\big(\bvt(\bp_1,\bp_3)\big)$, and $\delta_S$ is the $\delta$ function of the spin measure, $\int dS(s')\,\delta_S(s',b)\,g(s')=g(b)$, with $\delta_S(Rs',Rb)=\delta_S(s',b)$. We use two further properties. (a) Microscopic reversibility: $\overline{|\mathcal M|^2}(z_1,p_2;p_3,p_4)=\overline{|\mathcal M|^2}(z_3,p_4;p_1,p_2)$ with $\fs_3=R\fs_1$, so that the same $\overline W$ multiplies the gain and the loss terms. (b) Reversibility of the kick, $R\big(\bvt(\bp_3,\bp_1)\big)=R^{-1}\big(\bvt(\bp_1,\bp_3)\big)$, which holds exactly for the Dirac vertex and for the Wigner rotation of the pure boost (Secs.~S2 and S3). By (b), $\delta_S\big(s_1,R(\bvt(\bp_3,\bp_1))s_3\big)=\delta_S\big(s_3,R(\bvt(\bp_1,\bp_3))s_1\big)$: the same $\delta$ function describes the direct and the inverse collision.

\paragraph{Displacement of the parton.} In the gain term the parton distribution, $f_l(x+a_4,p_4)$, depends on the parton spins through $a_4$, Eq.~\eqref{eq:S-a4}. In kinetic theory the parton spin enters the rate only through its own kick, which turns $\fs_2$ into $\fs_4$, since no torque acts between the parton and the HQ, and $a_4$ is linear in $\fs_2$. Expanding in gradients,
\begin{equation}
f_l(x+a_4,p_4)=f_l(x,p_4)+a_4^i\,\partial_if_l(x,p_4)+\tfrac12a_4^ia_4^j\,\partial_i\partial_jf_l(x,p_4)+\mathcal O\big(a_4^3\partial^3f_l\big),
\label{eq:S-flexp}
\end{equation}
the terms odd in $a_4$ are odd under $\fs_2\to-\fs_2$ and vanish when the parton spins are summed over, $\int dS(s_2)\,\fs_2=0$. The sum over the parton spins therefore gives Eq.~\eqref{eq:S-rate} with
\begin{equation}
\Phi=f_l(x,p_4)+\tfrac12\avg{a_4^ia_4^j}_l\,\partial_i\partial_jf_l(x,p_4)+\mathcal O\big(a_4^4\partial^4f_l\big),
\label{eq:S-spinsum}
\end{equation}
where $\avg{\cdots}_l$ is the average over the parton spin, $\tfrac12\int dS(s_2)$, which by $\int dS\,\fs_a\fs_b=2\delta_{ab}$ is a quadratic form in the components of the M{\o}ller shifts of Eq.~\eqref{eq:S-a4}, $\avg{a_4^ia_4^j}_l\sim\hbar^2/m^2$. Relative to $f_l$ the correction is of order $(\hbar/mL)^2$: a second-order gradient correction over the microscopic length $\hbar/m$.

\paragraph{Homogeneous limit.} In a spatially homogeneous medium, all gradient corrections vanish identically, irrespective of the magnitude of the displacements. The estimates above quantify the corrections expected when departures from homogeneity are included. For a thermal mass $m\sim gT$, $\hbar/m$ is shorter by $g^3\ln g^{-1}$ than the transport mean free path of the partons, $\sim1/(g^4T\ln g^{-1})$~\cite{Arnold:2000dr}, which in turn is shorter than $L$ wherever kinetic theory applies. The correction in Eq.~\eqref{eq:S-spinsum} is therefore negligible, and in global equilibrium it vanishes. The displacement $a_3$ of the HQ, $|\ba_3|\lesssim0.03$~fm, is likewise small compared with the spread of the HQ distribution and with $L$. We take the homogeneous limit, in which $f_l$ does not depend on $x$. Corrections of order $|\ba_3|/L$ and $(\hbar/mL)^2$ couple the spin to the gradients of an inhomogeneous or rotating medium, as in nonlocal collision terms~\cite{Weickgenannt:2020aaf,Weickgenannt:2021cuo}, and lie beyond this limit. For the Dirac vertex the displacements, whatever their form, drop out in the same way.

\paragraph{Integration over the position of the HQ.} Define $F(t,z)=\int d^3x\,f_Q(t,\mathbf x,z)$. The free-streaming term gives $\int d^3x\,p\cdot\partial f_Q=E_p\partial_tF$, because $\int d^3x\,\mathbf v\cdot\nabla f_Q$ is a surface term that vanishes for a localized HQ distribution. The outgoing HQ emerges displaced, at $\mathbf x+\ba_3$ with $\ba_3$ independent of $\mathbf x$, and the translation $\mathbf x'=\mathbf x+\ba_3$, with unit Jacobian, gives $\int d^3x\,f_Q(\mathbf x+\ba_3,z_3)=F(z_3)$, since $f_l$ is uniform. With Eq.~\eqref{eq:S-rate},
\begin{equation}
E_{p_1}\partial_tF(z_1)=g_l\int dP_2\,dP_3\,dS_3\,dP_4\,\overline W\,\delta_S(s_3,Rs_1)\Big[F(z_3)\,f_l(p_4)-F(z_1)\,f_l(p_2)\Big],
\label{eq:S-Fmaster0}
\end{equation}
which contains no displacement: in a homogeneous medium the spin-dependent positions of the outgoing particles do not affect the momentum and spin distribution of the HQ.

\paragraph{The $\delta$ function of the HQ spin.} Unlike the parton spin, the HQ spin is not summed over: $F$ depends on it, and $\delta_S(s_3,Rs_1)$ must be kept. In the loss term $F(z_1)$ does not depend on $s_3$, and $\int dS_3\,\delta_S(s_3,Rs_1)=1$: the loss rate counts every collision of a HQ in the state $z_1$, wherever its spin is turned. In the gain term the $\delta$ function selects the spin of the HQ that enters the inverse collision, $\int dS_3\,\delta_S(s_3,Rs_1)\,F(\bp_3,\fs_3)=F(\bp_3,R\fs_1)$.

\paragraph{Loss rate.} Relabel $z_1=(\bp,\fs)$ and insert $1=\int d^3k\,\delta^3(\bp_3-\bp+\bk)$ in the loss term. The HQ transfers $\bk$ to the medium, $(\bp,\fs)\to\big(\bp-\bk,R(\bvt(\bp,\bp-\bk))\fs\big)$ and $\bp_2\to\bp_2+\bk$. The integrals over $\fs_3$, $\bp_3$, and, with $\delta^3$, over $\bp_4$ give the loss term $-F(\bp,\fs)\int d^3k\,w(\bp,\fs;\bk)$, with
\begin{equation}
w(\bp,\fs;\bk)=\frac{g_l}{8(2\pi\hbar)^5E_pE_{p-k}}\int\frac{d^3p_2}{E_{p_2}E_{p_2+k}}\,\overline{|\mathcal M|^2}(\bp,\fs,p_2;p-k,p_2+k)\,\delta\big(E_p+E_{p_2}-E_{p-k}-E_{p_2+k}\big)\,f_l(p_2),
\label{eq:S-wloss}
\end{equation}
the rate at which a HQ in the state $(\bp,\fs)$ transfers $\bk$ to the medium.

\paragraph{Gain rate.} In the gain term insert $1=\int d^3k\,\delta^3(\bp_3-\bp-\bk)$. The HQ arrives at $(\bp,\fs)$ from $\bp_3=\bp+\bk$, transferring $\bk$ to the medium, and the $\delta$ function sets its precollision spin to
\begin{equation*}
\fs_3=R\big(\bvt(\bp,\bp+\bk)\big)\fs\equiv\fs+\delta\fs,\qquad \delta\fs=H\bk+E\bk\bk+\mathcal O(k^3),
\end{equation*}
with $H$ and $E$ of Eq.~\eqref{eq:S-dsHE}: the kick of the forward collision $\bp\to\bp+\bk$, evaluated at $(\bp,\fs)$. By (a), $\overline W$ in the gain term is the rate of the inverse collision, $(z_3,p_4)\to(z,p_2)$. Integrating over $\bp_2=\bp_4+\bk$ with $\delta^3$ gives the gain term $+\int d^3k\,w_G(\bp,\fs;\bk)\,F(\bp+\bk,\fs+\delta\fs)$, with
\begin{equation}
w_G(\bp,\fs;\bk)=\frac{g_l}{8(2\pi\hbar)^5E_pE_{p+k}}\int\frac{d^3p_4}{E_{p_4}E_{p_4+k}}\,\overline{|\mathcal M|^2}(\bp+\bk,\fs+\delta\fs,p_4;p,p_4+k)\,\delta\big(E_{p+k}+E_{p_4}-E_p-E_{p_4+k}\big)\,f_l(p_4).
\label{eq:S-wgain}
\end{equation}

\paragraph{Gain rate from the loss rate.} Shift the arguments of Eq.~\eqref{eq:S-wloss} at fixed $\bk$, $\bp\to\bp+\bk$ and $\fs\to\fs+\delta\fs$. Then $\bp-\bk\to\bp$, $E_{p-k}\to E_p$, and, after renaming $\bp_2\to\bp_4$, every factor of Eq.~\eqref{eq:S-wloss} becomes the corresponding factor of Eq.~\eqref{eq:S-wgain}:
\begin{equation}
w_G(\bp,\fs;\bk)=w(\bp+\bk,\fs+\delta\fs;\bk).
\label{eq:S-gainloss}
\end{equation}
The shifted loss rate describes the transition $(\bp+\bk,\fs+\delta\fs)\to\big(\bp,R(\bvt(\bp+\bk,\bp))(\fs+\delta\fs)\big)=\big(\bp,R^{-1}(\bvt(\bp,\bp+\bk))R(\bvt(\bp,\bp+\bk))\fs\big)=(\bp,\fs)$, which is the gain transition. Two properties enter: microscopic reversibility (a), which makes the gain term carry the rate of the inverse collision, and the exact reversibility of the kick (b), which makes the precollision spin of the gain process the rotation of $\fs$ by the angle of the forward kick. For an irreversible map, such as the strained map $\Lambda$ of Sec.~S2 or any rotation with $\bvt(\bp+\bk,-\bk)\neq-\bvt(\bp,\bk)$, the shifted loss transition would end at a spin that differs from $\fs$ at $\mathcal O(k^2)$, and Eq.~\eqref{eq:S-gainloss} would fail.

\paragraph{Master equation.} Dividing Eq.~\eqref{eq:S-Fmaster0} by $E_p$ and using Eq.~\eqref{eq:S-gainloss},
\begin{equation}
\partial_tF(\bp,\fs,t)=\int d^3k\,\Big[w(\bp+\bk,\fs+\delta\fs;\bk)\,F(\bp+\bk,\fs+\delta\fs,t)-w(\bp,\fs;\bk)\,F(\bp,\fs,t)\Big],\qquad \fs+\delta\fs=R\big(\bvt(\bp,\bp+\bk)\big)\fs,
\label{eq:S-master}
\end{equation}
which is Eq.~\eqref{eq:master}. The change of variables $\tilde\bp=\bp+\bk$, $\tilde\fs=\fs+\delta\fs$ has unit Jacobian, since the kick is a rotation, so $d\int d^3p\,dS\,F/dt=0$.


\unitmark{S06}
\section*{S6. Fokker--Planck equation from the Taylor expansion of the collision integral}

\paragraph{Phase-space notation.} Let $z=(\bp,\fs)$, with the index $\alpha$ running over $\{p_a,\fs_i\}$ and $\partial_\alpha\in\{\partial_{p_a},\partial_{\fs_i}\}$. The jump of the gain term of Eq.~\eqref{eq:S-master} is $\delta=(\delta_{\bp},\delta_{\fs})$ with
\begin{equation}
\delta_{p_a}=k_a,\qquad \delta_{\fs_i}=(H\bk)_i+(E\bk\bk)_i ,
\label{eq:S-jump}
\end{equation}
split by order in $k$ as $\delta^{(1)}=(\bk,H\bk)$ and $\delta^{(2)}=(\mathbf 0,E\bk\bk)$. The tensors $H$ and $E$ are evaluated at $z$ and depend on $z$ but not on $\bk$. At fixed $\bk$ write $\Phi(z)\equiv w(z;\bk)\,F(z,t)$; the integrand of Eq.~\eqref{eq:S-master} is $\Phi(z+\delta)-\Phi(z)$.

\paragraph{Taylor expansion along a path.} Since $\delta$ vanishes for $\bk=0$, define the path $\varphi(\sigma)=\Phi\big(\bp+\sigma\bk,\,\fs+\sigma H\bk+\sigma^2E\bk\bk\big)$, with $\varphi(0)=\Phi(z)$ and $\varphi(1)=\Phi(z+\delta)+\mathcal O(k^3)$. Taylor's theorem with Lagrange remainder on $[0,1]$ gives
\begin{equation}
\varphi(1)-\varphi(0)=\varphi'(0)+\tfrac12\varphi''(0)+\tfrac16\varphi'''(\xi),\qquad \xi\in(0,1).
\label{eq:S-Lagrange}
\end{equation}
The path derivatives are
\begin{align}
\varphi'(\sigma)&=k_a\,\partial_{p_a}\Phi+\big[(H\bk)_i+2\sigma(E\bk\bk)_i\big]\partial_{\fs_i}\Phi,\nonumber\\
\varphi''(\sigma)&=k_ak_b\,\partial^2_{p_ap_b}\Phi+2k_a\big[(H\bk)_i+2\sigma(E\bk\bk)_i\big]\partial^2_{p_a\fs_i}\Phi\nonumber\\
&\quad+\big[(H\bk)_i+2\sigma(E\bk\bk)_i\big]\big[(H\bk)_j+2\sigma(E\bk\bk)_j\big]\partial^2_{\fs_i\fs_j}\Phi+2(E\bk\bk)_i\,\partial_{\fs_i}\Phi,
\label{eq:S-pathder}
\end{align}
with all derivatives of $\Phi$ evaluated on the path. Each further $\sigma$-derivative brings at least one more power of $k$, so $\varphi'''=\mathcal O(k^3)$. At $\sigma=0$,
\begin{equation}
\Phi(z+\delta)-\Phi(z)=\big(\delta^{(1)}_\alpha+\delta^{(2)}_\alpha\big)\partial_\alpha\Phi+\tfrac12\,\delta^{(1)}_\alpha\delta^{(1)}_\beta\,\partial_\alpha\partial_\beta\Phi+\mathcal O(k^3).
\label{eq:S-Taylor2}
\end{equation}
The neglected terms involve the third moments of $\bk$; relative to the retained ones they are of order $|\bk|/|\bp|\sim(T/M)^{1/2}$ for a thermal HQ.

\paragraph{Divergence form.} For any phase-space vector field $v_\alpha(z)$,
\begin{equation}
v_\alpha\partial_\alpha\Phi=\partial_\alpha(v_\alpha\Phi)-(\partial_\alpha v_\alpha)\Phi,\qquad
\tfrac12v_\alpha v_\beta\,\partial_\alpha\partial_\beta\Phi=\tfrac12\partial_\alpha\partial_\beta(v_\alpha v_\beta\Phi)-\partial_\alpha\big[\partial_\beta(v_\alpha v_\beta)\,\Phi\big]+\tfrac12\partial_\alpha\partial_\beta(v_\alpha v_\beta)\,\Phi .
\label{eq:S-divid}
\end{equation}
Applying the first identity with $v=\delta^{(1)}+\delta^{(2)}$ and the second with $v=\delta^{(1)}$ to Eq.~\eqref{eq:S-Taylor2},
\begin{equation}
\Phi(z+\delta)-\Phi(z)=\partial_\alpha\Big\{\big[\delta_\alpha-\partial_\beta\big(\delta^{(1)}_\alpha\delta^{(1)}_\beta\big)\big]\Phi\Big\}+\tfrac12\partial_\alpha\partial_\beta\big(\delta^{(1)}_\alpha\delta^{(1)}_\beta\Phi\big)+\Big[-\partial_\alpha\delta_\alpha+\tfrac12\partial_\alpha\partial_\beta\big(\delta^{(1)}_\alpha\delta^{(1)}_\beta\big)\Big]\Phi+\mathcal O(k^3).
\label{eq:S-divform}
\end{equation}

\paragraph{Kramers--Moyal coefficients.} The derivatives $\partial_\alpha$ act on $z$ at fixed $\bk$, so they commute with the integral over $\bk$, and $F$ can be taken out of each integral. Writing
\begin{equation*}
\avg{X}\equiv\int d^3k\;w(\bp,\fs;\bk)\,X,\qquad \sA_a=\avg{k_a},\qquad \sB_{ab}=\avg{k_ak_b},
\end{equation*}
Eq.~\eqref{eq:S-master} becomes
\begin{equation}
\partial_tF=\partial_\alpha\big(\sC_\alpha F\big)+\tfrac12\partial_\alpha\partial_\beta\big(\sD_{\alpha\beta}F\big)+\mathsf K\,F,
\label{eq:S-FPgen}
\end{equation}
with
\begin{equation}
\sC_\alpha=\Big\langle\delta_\alpha-\partial_\beta\big(\delta^{(1)}_\alpha\delta^{(1)}_\beta\big)\Big\rangle,\qquad
\sD_{\alpha\beta}=\Big\langle\delta^{(1)}_\alpha\delta^{(1)}_\beta\Big\rangle,\qquad
\mathsf K=\Big\langle-\partial_\alpha\delta_\alpha+\tfrac12\partial_\alpha\partial_\beta\big(\delta^{(1)}_\alpha\delta^{(1)}_\beta\big)\Big\rangle,
\label{eq:S-CDK}
\end{equation}
where $\partial_\beta$ inside the averages acts on $\delta$ only.

\paragraph{Identities of the kick.} With $\bvt_1=c_p\,\bk\times\bp$ and $\bvt_2=\tfrac12(\bk\cdot\partial_{\bp})\bvt_1$ (Sec.~S4), $H\bk=\bvt_1\times\fs$, $E^{\rm rot}\bk\bk=\bvt_2\times\fs$, and $E^{\rm comp}\bk\bk=\tfrac12\bvt_1\times(\bvt_1\times\fs)$. Since $\bvt_{1,2}$ do not depend on $\fs$ and $\partial_{\fs_j}(\bvt\times\fs)_i=\epsilon_{i\ell j}\vartheta_\ell$,
\begin{align}
&\partial_{\fs_i}(H\bk)_i=0,\qquad \partial_{\fs_i}(E^{\rm rot}\bk\bk)_i=0,\qquad \partial_{\fs_i}(E^{\rm comp}\bk\bk)_i=-|\bvt_1|^2,\nonumber\\
&(\bk\cdot\partial_{\bp})(H\bk)_i=2(E^{\rm rot}\bk\bk)_i,\qquad
\partial_{\fs_j}\big[(H\bk)_i(H\bk)_j\big]=2(E^{\rm comp}\bk\bk)_i,\qquad
\tfrac12\partial^2_{\fs_i\fs_j}\big[(H\bk)_i(H\bk)_j\big]=-|\bvt_1|^2 .
\label{eq:S-kickid}
\end{align}
The fourth is the midpoint rule; the fifth follows from $(\bvt_1\times\fs)_j\,\epsilon_{i\ell j}\vartheta_{1\ell}=[\bvt_1\times(\bvt_1\times\fs)]_i$. Also $(\bk\cdot\partial_{\bp})\,\partial_{\fs_i}(H\bk)_i=0$.

\paragraph{Components.} With $\partial_{p_a}k_b=0$, the diffusion matrix is
\begin{equation}
\sD_{p_ap_b}=\sB_{ab},\qquad \sD_{p_a\fs_i}=\avg{k_a(H\bk)_i}=H_{ib}\sB_{ab},\qquad \sD_{\fs_i\fs_j}=\avg{(H\bk)_i(H\bk)_j}=H_{ia}H_{jb}\sB_{ab}.
\label{eq:S-Dcomp}
\end{equation}
The momentum drift is
\begin{equation}
\sC_{p_a}=\Big\langle k_a-\partial_{p_b}(k_ak_b)-k_a\,\partial_{\fs_j}(H\bk)_j\Big\rangle=\sA_a ,
\label{eq:S-Cp}
\end{equation}
since $\partial_{p_b}(k_ak_b)=0$ and $\partial_{\fs_j}(H\bk)_j=0$. The spin drift is, by Eq.~\eqref{eq:S-kickid},
\begin{equation}
\sC_{\fs_i}=\Big\langle(H\bk)_i+(E\bk\bk)_i-(\bk\cdot\partial_{\bp})(H\bk)_i-\partial_{\fs_j}\big[(H\bk)_i(H\bk)_j\big]\Big\rangle
=\Big\langle(H\bk)_i-(E\bk\bk)_i\Big\rangle=H_{ia}\sA_a-E_{iab}\sB_{ab}.
\label{eq:S-Cs}
\end{equation}
The two $\partial_\beta$ terms double the second-order kick and reverse its sign. The constant term vanishes,
\begin{equation}
\mathsf K=\Big\langle-\partial_{\fs_i}(E\bk\bk)_i+(\bk\cdot\partial_{\bp})\,\partial_{\fs_i}(H\bk)_i+\tfrac12\partial^2_{\fs_i\fs_j}\big[(H\bk)_i(H\bk)_j\big]\Big\rangle=\avg{|\bvt_1|^2+0-|\bvt_1|^2}=0,
\label{eq:S-K0}
\end{equation}
as required by $d\int d^3p\,dS\,F/dt=0$, because the kick is a rotation and the Jacobian of Eq.~\eqref{eq:S-master} is one. Hence the joint Fokker--Planck equation
\begin{align}
\partial_tF=\;&\partial_{p_a}\big(\sA_aF\big)+\partial_{\fs_i}\big[\big(H_{ia}\sA_a-E_{iab}\sB_{ab}\big)F\big]\nonumber\\
&+\tfrac12\partial^2_{p_ap_b}\big(\sB_{ab}F\big)+\partial^2_{p_a\fs_i}\big(H_{ib}\sB_{ab}F\big)+\tfrac12\partial^2_{\fs_i\fs_j}\big(H_{ia}H_{jb}\sB_{ab}F\big).
\label{eq:S-FPjoint}
\end{align}
The spin sector contains no transport coefficient of its own: it is slaved to the momentum drag $\sA$ and diffusion $\sB$ through the kick tensors.


\unitmark{S07}
\section*{S7. Isotropic medium: detailed balance, Einstein relations, and the spin Fokker--Planck equation}

\paragraph{Detailed balance.} For partons in equilibrium at rest, $f_l=e^{-E_p/T}$, the rates of Eq.~\eqref{eq:S-wloss} obey
\begin{equation}
w(\bp+\bk,\fs+\delta\fs;\bk)\,e^{-E_{p+k}/T}=w(\bp,\fs;-\bk)\,e^{-E_p/T}.
\label{eq:S-DB-1}
\end{equation}
To see this, write $w(\bp+\bk,\fs+\delta\fs;\bk)$ from Eq.~\eqref{eq:S-wgain} and rename $\bp_4=\bp_2-\bk$. The amplitude becomes $\overline{|\mathcal M|^2}(\bp+\bk,\fs+\delta\fs,p_2-k;p,p_2)$, which by microscopic reversibility equals $\overline{|\mathcal M|^2}(\bp,\fs,p_2;p+k,p_2-k)$, the amplitude of $w(\bp,\fs;-\bk)$. The energy factors and the $\delta$ functions coincide, and energy conservation gives $f_l(p_2-k)=f_l(p_2)\,e^{(E_{p+k}-E_p)/T}$. Relabeling $\bk\to-\bk$ in the loss term of Eq.~\eqref{eq:S-master},
\begin{equation*}
\partial_tF(\bp,\fs)=\int d^3k\,\Big[w(\bp+\bk,\fs+\delta\fs;\bk)\,F(\bp+\bk,\fs+\delta\fs)-w(\bp,\fs;-\bk)\,F(\bp,\fs)\Big],
\end{equation*}
the gain transition $(\bp+\bk,\fs+\delta\fs)\to(\bp,\fs)$ and the loss transition $(\bp,\fs)\to\big(\bp+\bk,R(\bvt(\bp,\bp+\bk))\fs\big)=(\bp+\bk,\fs+\delta\fs)$ are exact inverses. By Eq.~\eqref{eq:S-DB-1} they cancel pair by pair for
\begin{equation*}
F_{\rm eq}(\bp,\fs)=\mathcal N\,e^{-E_p/T},
\end{equation*}
which does not depend on the spin: the stationary state is unpolarized.

\paragraph{Generalized Einstein relation.} Detailed balance makes the probability current vanish in equilibrium, not only its divergence. For the truncated equation~\eqref{eq:S-FPjoint} this means $\sC_\alpha F_{\rm eq}+\tfrac12\partial_\beta(\sD_{\alpha\beta}F_{\rm eq})=0$, i.e.,
\begin{equation}
\sC_\alpha=-\tfrac12\partial_\beta\sD_{\alpha\beta}-\tfrac12\sD_{\alpha\beta}\,\partial_\beta\psi,\qquad \psi=\ln F_{\rm eq}=-\frac{E_p}{T}+\text{const},
\label{eq:S-Einstein}
\end{equation}
under which Eq.~\eqref{eq:S-FPjoint} takes the form
\begin{equation}
\partial_tF=\partial_\alpha\Big[\tfrac12\sD_{\alpha\beta}\,F_{\rm eq}\,\partial_\beta\big(F/F_{\rm eq}\big)\Big],
\label{eq:S-FPeq}
\end{equation}
which $F_{\rm eq}$ annuls. We now evaluate the coefficients and check Eq.~\eqref{eq:S-Einstein} component by component.

\paragraph{Coefficients in an isotropic medium.} For a rate that does not depend on the HQ spin and a medium at rest,
\begin{equation}
\sA_a=\gamma(|\bp|)\,p_a,\qquad \sB_{ab}=\kappa_L\,\hat p_a\hat p_b+\kappa_T\big(\delta_{ab}-\hat p_a\hat p_b\big),
\label{eq:S-AB}
\end{equation}
with $\kappa_{L,T}$ functions of $|\bp|$. The drag exerts no torque, $H_{ia}\sA_a=\gamma c_p\big[p_i(\bp\cdot\fs)-p_i(\bp\cdot\fs)\big]=0$. Because $p_i\sB_{ij}=\kappa_Lp_j$, the second-order part of the angle averages to zero,
\begin{equation}
E^{\rm rot}_{mij}\sB_{ij}\propto\avg{(\bp\cdot\bk)\,\bk\times\bp}=(\sB\bp)\times\bp=\kappa_L\,\bp\times\bp=0 ,
\label{eq:S-Erot0}
\end{equation}
and drops out of all transport coefficients. Only the transverse coefficient enters the spin sector, since $\bvt_1=c_p\,\bk\times\bp$ involves only the component of $\bk$ across $\bp$: $\avg{\vartheta_{1m}\vartheta_{1n}}=c_p^2\kappa_T\big(\bp^2\delta_{mn}-p_mp_n\big)$. Hence $E^{\rm comp}_{iab}\sB_{ab}=\tfrac12\avg{\bvt_1(\bvt_1\cdot\fs)-|\bvt_1|^2\fs}_i=-\tfrac12c_p^2\kappa_T\big[\bp^2\fs_i+(\bp\cdot\fs)\,p_i\big]$, and Eqs.~\eqref{eq:S-Dcomp}--\eqref{eq:S-Cs} give
\begin{align}
\sC_{p_a}&=\gamma\,p_a,\qquad \sC_{\fs_i}=\tfrac12c_p^2\kappa_T\big[\bp^2\fs_i+(\bp\cdot\fs)\,p_i\big],\nonumber\\
\sD_{p_ap_b}&=\sB_{ab},\qquad \sD_{p_a\fs_i}=\kappa_T\,H_{ia}=c_p\kappa_T\big[p_i\fs_a-\delta_{ia}(\bp\cdot\fs)\big],\nonumber\\
\sD_{\fs_i\fs_j}&=c_p^2\kappa_T\big[(\bp\cdot\fs)^2\delta_{ij}-(\bp\cdot\fs)(p_i\fs_j+\fs_ip_j)+\fs^2p_ip_j\big],
\label{eq:S-coeffs}
\end{align}
with $c_p=1/[M(E_p+M)]$ for the torque-free kick and $c_p=-1/[E_p(E_p+M)]$ for the Dirac kick. These hold without assuming $E_p\simeq M$. In $\sD_{p_a\fs_i}$ the $\kappa_L$ terms cancel because $H_{ia}\hat p_a=0$. The spin drift and the spin diffusion are quadratic in $c_p$, whereas the mixed block is linear: the Dirac kick gives a mixed block of the opposite sign to that of the torque-free kick, and the same spin blocks up to the factor $M^2/E_p^2$.

\paragraph{Einstein relations.} With $\partial_{\bp}\psi=-\mathbf v/T$, $\mathbf v=\bp/E_p$, and $\partial_{\fs}\psi=0$:

\emph{Spin.} Since $H_{ia}p_a=0$, the term $\sD_{\fs_ip_a}\partial_{p_a}\psi$ vanishes; $\partial_{p_a}\sD_{p_a\fs_i}=0$ for any $\kappa_T(|\bp|)$; and $\partial_{\fs_j}\sD_{\fs_i\fs_j}=-c_p^2\kappa_T\big[\bp^2\fs_i+(\bp\cdot\fs)\,p_i\big]$. The spin components of Eq.~\eqref{eq:S-Einstein} reduce to $\sC_{\fs_i}=-\tfrac12\partial_{\fs_j}\sD_{\fs_i\fs_j}$, which Eq.~\eqref{eq:S-coeffs} satisfies identically. The spin drift is entirely the drift that keeps the uniform distribution on the sphere stationary; the spin sector needs no Einstein relation of its own, because the kick is a rotation.

\emph{Momentum.} Since $\partial_{\fs_i}\sD_{p_a\fs_i}=\kappa_T\,\partial_{\fs_i}H_{ia}=0$, the momentum components give $\sA_a=\sB_{ab}v_b/(2T)-\tfrac12\partial_{p_b}\sB_{ab}$, i.e.,
\begin{equation}
\gamma(|\bp|)=\frac{\kappa_L}{2E_pT}-\frac{1}{2|\bp|}\frac{d\kappa_L}{d|\bp|}-\frac{\kappa_L-\kappa_T}{\bp^2},
\label{eq:S-gammaEinstein}
\end{equation}
the relativistic Einstein relation for the drag. For $\kappa_L=\kappa_T=\kappa$ independent of $|\bp|$ and $E_p\simeq M$ it reduces to $\kappa=2\gamma MT$.

\paragraph{Joint Fokker--Planck equation.} With Eq.~\eqref{eq:S-coeffs}, Eq.~\eqref{eq:S-FPjoint} reads
\begin{align}
\partial_tF=\;&\partial_{p_a}\big(\gamma\,p_aF\big)+\tfrac12\partial^2_{p_ap_b}\big(\sB_{ab}F\big)+\partial^2_{p_a\fs_i}\Big\{c_p\kappa_T\big[p_i\fs_a-\delta_{ia}(\bp\cdot\fs)\big]F\Big\}\nonumber\\
&+\partial_{\fs_i}\Big\{\tfrac12c_p^2\kappa_T\big[\bp^2\fs_i+(\bp\cdot\fs)\,p_i\big]F\Big\}
+\tfrac12\partial^2_{\fs_i\fs_j}\Big\{c_p^2\kappa_T\big[(\bp\cdot\fs)^2\delta_{ij}-(\bp\cdot\fs)(p_i\fs_j+\fs_ip_j)+\fs^2p_ip_j\big]F\Big\}.
\label{eq:S-FPiso}
\end{align}
For the torque-free kick with $E_p\simeq M$, $c_p=1/(2M^2)$, and $\kappa_L=\kappa_T=\kappa=2\gamma MT$,
\begin{align}
\partial_tF=\;&\gamma\,\partial_{p_a}\big(p_aF\big)+\gamma MT\,\nabla_{\bp}^2F+\frac{\gamma T}{M}\,\partial^2_{p_a\fs_i}\Big\{\big[p_i\fs_a-\delta_{ia}(\bp\cdot\fs)\big]F\Big\}\nonumber\\
&+\frac{\gamma T}{4M^3}\,\partial_{\fs_i}\Big\{\big[\bp^2\fs_i+(\bp\cdot\fs)\,p_i\big]F\Big\}
+\frac{\gamma T}{4M^3}\,\partial^2_{\fs_i\fs_j}\Big\{\big[(\bp\cdot\fs)^2\delta_{ij}-(\bp\cdot\fs)(p_i\fs_j+\fs_ip_j)+\fs^2p_ip_j\big]F\Big\}.
\label{eq:S-FPNR}
\end{align}
For the Dirac kick the mixed term changes sign, and the other terms are the same at this order. With $\bp^2\sim MT$ and $|\fs|\sim1$, the momentum terms act at the rate $\gamma$, the mixed term at $\gamma T/M$, and the spin terms at $\gamma(T/M)^2$.

\paragraph{Spin Fokker--Planck equation.} Momentum relaxes on $\tau_p\sim1/\gamma$, the spin on a time longer by $(M/T)^2$. On the spin time scale $F(\bp,\fs,t)\simeq F_{\rm eq}(\bp)\,\chi(\fs,t)$, with $\int d^3p\,F_{\rm eq}=1$. Integrating Eq.~\eqref{eq:S-FPiso} over $\bp$ removes the momentum and mixed terms, which are total $\bp$-derivatives:
\begin{equation}
\partial_t\chi=\partial_{\fs_i}\big(\avg{\sC_{\fs_i}}_p\,\chi\big)+\tfrac12\partial^2_{\fs_i\fs_j}\big(\avg{\sD_{\fs_i\fs_j}}_p\,\chi\big),\qquad \avg{X}_p\equiv\int d^3p\,F_{\rm eq}(\bp)\,X .
\label{eq:S-chi}
\end{equation}
For isotropic $F_{\rm eq}$ and any $h(|\bp|)$, $\avg{p_ip_j\,h}_p=\tfrac13\delta_{ij}\avg{\bp^2h}_p$, so $\avg{\sD_{\fs_i\fs_j}}_p=2\Ds\big(\fs^2\delta_{ij}-\fs_i\fs_j\big)$ and $\avg{\sC_{\fs_i}}_p=2\Ds\,\fs_i=-\tfrac12\partial_{\fs_j}\avg{\sD_{\fs_i\fs_j}}_p$. Hence
\begin{equation}
\partial_t\chi=\Ds\,\partial_{\fs_i}\Big[\big(\fs^2\delta_{ij}-\fs_i\fs_j\big)\partial_{\fs_j}\chi\Big]=\Ds\,(\fs\times\partial_{\fs})^2\chi,\qquad
\Ds=\frac13\avg{\kappa_T\,c_p^2\,\bp^2}_p ,
\label{eq:S-spinFP}
\end{equation}
rotational diffusion on the sphere $|\fs|=\sqrt3$, with $(\fs\times\partial_{\fs})^2=-\Lop^2$. A multipole of order $\ell$ decays at the rate $\ell(\ell+1)\Ds$; the polarization of $\chi=1+\bPol\cdot\fs$ decays as $e^{-2\Ds t}$. For $E_p\simeq M$, where $c_p^2\to1/(4M^4)$ for both kicks, $\avg{\bp^2}_p=3MT$ and $\kappa_T=\kappa=2\gamma MT$,
\begin{equation}
\Ds=\frac{\kappa T}{4M^3}=\frac{\gamma}{2}\Big(\frac{T}{M}\Big)^2 .
\label{eq:S-DsNR}
\end{equation}


\unitmark{S08}
\section*{S8. Chromomagnetic channel and the Einstein-like relation}

\paragraph{Torques on the spin.} The torque-free kick of kinetic theory, Sec.~S2, rests on the absence of torque: the parton transfers momentum but does not act on the HQ spin, which turns only through the shift of the rest frame, the Thomas term. The color field of a parton does, however, exert torques on the color-magnetic moment of the HQ. The Dirac vertex of Sec.~S3 contains one of them, the Larmor precession in the motional field $-\mathbf v\times\mathbf E$. The chromomagnetic coupling contains the other, the Larmor precession in the color-magnetic field $\mathbf B$ of the partons, which needs no momentum transfer. Together they capture the interaction of the light partons with the HQ spin that the kinetic description leaves out by construction.

\paragraph{Spin Hamiltonian.} The heavy-quark Lagrangian to order $1/M^2$ contains the spin-dependent operators $c_Fg\,\psi^\dagger\bm\sigma\cdot\mathbf B\psi/(2M)$ and $ic_Sg\,\psi^\dagger\bm\sigma\cdot(\mathbf D\times\mathbf E-\mathbf E\times\mathbf D)\psi/(8M^2)$~\cite{Manohar:1997qy}. For a slow HQ with momentum $\bp$, which changes on the time $\tau_p\gg1/T$ over which the fields are correlated, they give the spin Hamiltonian~\eqref{eq:Hspin}, $H_s=-(g/M)\mathbf S\cdot[c_F\mathbf B+(c_S/2M)\mathbf E\times\bp]$, and the Heisenberg equation $d\mathbf S/dt=i[H_s,\mathbf S]=\bm\omega\times\mathbf S$ with the angular velocity
\begin{equation}
\bm\omega=\bm\omega_B+\bm\omega_E,\qquad \bm\omega_B=-\frac{c_Fg}{M}\mathbf B,\qquad \bm\omega_E=-\frac{c_Sg}{2M^2}\,\mathbf E\times\bp .
\label{eq:S-omega}
\end{equation}

\paragraph{Consistency with the BMT equation.} Let the gyromagnetic ratio be $g_{\rm BMT}$ and the charge $e$, to be replaced by the color coupling $g$ of a given exchange. In the nonrelativistic limit, $\gamma\to1$ with the terms linear in $\mathbf v$ kept, the two parts of Eq.~\eqref{eq:S-TL} become
\begin{equation}
\bOm_T=\frac{e}{2M}\,\mathbf E\times\mathbf v+\mathcal O(\mathbf v^2),\qquad
\bOm_L=-\frac{g_{\rm BMT}\,e}{2M}\big(\mathbf B-\mathbf v\times\mathbf E\big)+\mathcal O(\mathbf v^2).
\label{eq:S-TLNR}
\end{equation}
The Thomas term comes from the electric force alone, since the magnetic force $e\mathbf v\times\mathbf B$ gives $\mathbf a\times\mathbf v=\mathcal O(\mathbf v^2)$. Hence $\bOm_T+\bOm_L=-\tfrac{g_{\rm BMT}e}{2M}\mathbf B+\tfrac{(g_{\rm BMT}-1)e}{2M}\mathbf v\times\mathbf E$. With $\bp=M\mathbf v$ this is Eq.~\eqref{eq:S-omega} with
\begin{equation}
c_F=\frac{g_{\rm BMT}}{2},\qquad c_S=g_{\rm BMT}-1=2c_F-1 .
\label{eq:S-cFcS}
\end{equation}
The magnetic coupling is therefore pure Larmor precession, a torque on the moment, with no Thomas part at leading order. The spin-orbit coefficient is the Larmor term in the motional field, $2c_F$, minus the Thomas term, $1$, and the BMT equation reproduces the relation $c_S=2c_F-1$ that reparametrization invariance imposes~\cite{Luke:1992cs,Manohar:1997qy}. At tree level, $c_F=c_S=1$ corresponds to $g_{\rm BMT}=2$, the Dirac value of Sec.~S3. The torque-free kick keeps only the Thomas term: it is the case $g_{\rm BMT}=0$, $c_F=0$, $c_S=-1$, for which $\bm\omega_E$ gives the first-order kick with $\lambda=-c_S=1$, and $\bm\omega_B=0$. The magnetic force turns the momentum by $d\bm\phi_B=-g\mathbf B\,dt/M$ and the spin by $c_Fd\bm\phi_B$: for $c_F=1$ spin and momentum turn alike and the helicity is conserved, as for $g_{\rm BMT}=2$ in Eq.~\eqref{eq:S-BMTcov}, where $s^\mu$ and $u^\mu$ are turned by the same Lorentz transformation.

\paragraph{Rotational diffusion.} For a stochastic angular velocity with correlation time short compared with the spin relaxation time, the spin distribution on the sphere obeys a FP equation with the rotational diffusion tensor
\begin{equation}
D_{ab}=\frac12\int_{-\infty}^{\infty}dt\,\avg{\omega_a(t)\,\omega_b(0)},
\label{eq:S-Dab}
\end{equation}
and for $D_{ab}=\Ds\delta_{ab}$ it reduces to $\partial_t\chi=\Ds(\fs\times\partial_{\fs})^2\chi$, so that $\avg{\fs}$ decays at $2\Ds$. The color-field correlators are defined, with the Wilson lines and the color normalization of Refs.~\cite{Caron-Huot:2009uh,Bouttefeux:2020ycy,Bollweg:2025hqd}, by
\begin{equation}
\int dt\,\avg{gE_i(t)\,gE_j(0)}=\kappa_E\,\delta_{ij},\qquad \int dt\,\avg{gB_i(t)\,gB_j(0)}=\kappa_B\,\delta_{ij},
\label{eq:S-kappas}
\end{equation}
so that a static HQ has $\avg{\Delta p_i\Delta p_j}=\kappa_E\delta_{ij}\Delta t$. The cross correlation $\avg{E_i(t)B_j(0)}$ is a pseudotensor, since $\mathbf E$ is a vector and $\mathbf B$ an axial vector. In an isotropic medium it would have to be proportional to $\delta_{ij}$, which is a true tensor, so it vanishes in a parity-invariant medium, and $D_{ab}=D^E_{ab}+D^B_{ab}$.

\paragraph{Electric channel.} At fixed $\bp$, Eqs.~\eqref{eq:S-omega}--\eqref{eq:S-kappas} give
\begin{equation}
D^E_{ab}(\bp)=\frac{c_S^2}{8M^4}\,\epsilon_{acd}\epsilon_{bef}\,\kappa_E\delta_{ce}\,p_dp_f=\frac{c_S^2\kappa_E}{8M^4}\big(\bp^2\delta_{ab}-p_ap_b\big),
\label{eq:S-DEp}
\end{equation}
which is $\tfrac12$ of the covariance $\avg{d\vartheta_id\vartheta_j}/dt=c_p^2\kappa_T(\bp^2\delta_{ij}-p_ip_j)$ of the kick, Sec.~S7, with $c_p\to-c_S/(2M^2)$ and $\kappa_T=\kappa_E$. Averaging over the thermal momentum, $\avg{p_dp_f}=MT\delta_{df}$, and using $\epsilon_{acd}\epsilon_{bcd}=2\delta_{ab}$,
\begin{equation}
\mathcal D_E=\frac{c_S^2\kappa_E}{8M^4}\cdot2MT=\frac{c_S^2\kappa_E\,T}{4M^3}=\frac{c_S^2\kappa_E}{2M^2}\cdot\frac{T}{2M} .
\label{eq:S-DE}
\end{equation}
Since $c_S^2=1$ at tree level, the electric channel of the effective theory has the same rate as the torque-free kick in the static limit: the Larmor term reverses the rotation, $\lambda_D\to-1$, but does not change its magnitude.

\paragraph{Magnetic channel.} With Eq.~\eqref{eq:S-omega}, $\avg{d\vartheta_{B,i}\,d\vartheta_{B,j}}=c_F^2\kappa_B\delta_{ij}\,dt/M^2$ and
\begin{equation}
\mathcal D_B=\frac{c_F^2\kappa_B}{2M^2} .
\label{eq:S-DB}
\end{equation}
Treating $d\bm\phi_B=-g\mathbf B\,dt/M$ as a Stratonovich rotation of $\bp$ and of $\fs$ (the latter multiplied by $c_F$) gives the diffusion blocks
\begin{equation}
\sD^{pp}_{ab}=\frac{\kappa_B}{M^2}\big(\bp^2\delta_{ab}-p_ap_b\big),\qquad
\sD^{ss}_{mn}=\frac{c_F^2\kappa_B}{M^2}\,\mathcal M_{mn},\qquad
\sD^{ps}_{ai}=\frac{c_F\kappa_B}{M^2}\big[\delta_{ai}(\bp\cdot\fs)-p_i\fs_a\big],
\label{eq:S-magblocks}
\end{equation}
whose momentum part, averaged over directions, is the magnetic contribution $\tfrac23\avg{\mathbf v^2}\kappa_B$ to $\kappa$. The Itô correction gives the drifts $\sC_p=(\kappa_B/M^2)\bp$ and $\sC_s=(c_F^2\kappa_B/M^2)\fs$, which coincide with $-\tfrac12\partial_\beta\sD_{\alpha\beta}$. Since $\sD^{pp}\bp=0$ and $\sD^{ps}_{ai}p_a=0$, the terms $\sD_{\alpha\beta}\partial_\beta\psi$ vanish for $\psi=-E_p/T$, and the generalized Einstein relation~\eqref{eq:S-Einstein} holds identically, as for the electric channel. The magnetic rotations conserve $|\bp|$ and, for $c_F=1$, the helicity $\bp\cdot\fs$, so the magnetic channel alone does not select the equilibrium; together with the drag and the electric channel the stationary state is $F_{\rm eq}\propto e^{-E_p/T}$, unpolarized. The spin blocks do not depend on $\bp$, and the momentum average gives Eq.~\eqref{eq:S-spinFP} with $\mathcal D_B$.

\paragraph{Ordering in $T/M$ and the Einstein-like relation.} Equations~\eqref{eq:S-DE} and \eqref{eq:S-DB} give
\begin{equation}
\frac{\mathcal D_E}{\mathcal D_B}=\frac{c_S^2\kappa_E}{2c_F^2\kappa_B}\,\frac TM .
\label{eq:S-ratio}
\end{equation}
The origin of the factor $T/M$ is the velocity in the spin-orbit coupling. In the power counting of the effective theory, with $|\bp|\sim\sqrt{MT}$, $|\mathbf v|\sim(T/M)^{1/2}$, and color fields of the same order, $|\bm\omega_B|\sim g|\mathbf B|/M$ and $|\bm\omega_E|\sim|\mathbf v|\,g|\mathbf E|/M$, so the electric rate carries $\mathbf v^2\sim T/M$ relative to the magnetic one. In momentum diffusion the roles are exchanged. The force on the HQ is $g\mathbf E+\mathbf v\times g\mathbf B$, so
\begin{equation}
\avg{\Delta p_i\Delta p_j}/\Delta t=\kappa_E\delta_{ij}+\kappa_B\big(\mathbf v^2\delta_{ij}-v_iv_j\big)\quad\Longrightarrow\quad\kappa=\kappa_E+\kappa_{\rm mag},\qquad \kappa_{\rm mag}=\tfrac23\avg{\mathbf v^2}\kappa_B
\label{eq:S-kappatot}
\end{equation}
after the angular average~\cite{Bouttefeux:2020ycy,Bollweg:2025hqd,Laine:2021uzs}. With $\avg{\mathbf v^2}=3T/M$ at leading order, $\kappa_{\rm mag}=2T\kappa_B/M$, and Eqs.~\eqref{eq:S-DE} and \eqref{eq:S-DB} become
\begin{equation}
\mathcal D_E=\frac{c_S^2(T/M)^2\kappa_E}{4MT},\qquad \mathcal D_B=\frac{c_F^2\kappa_{\rm mag}}{4MT},
\label{eq:S-DEB12}
\end{equation}
which is Eq.~\eqref{eq:Ds12}. Both channels relate the spin relaxation to the part of the momentum diffusion that comes from the same correlator. Measured in units of the momentum-relaxation rate $\gamma=\kappa/(2MT)$, $\mathcal D_E/\gamma=(c_S^2\kappa_E/2\kappa)(T/M)^2$ and $\mathcal D_B/\gamma=c_F^2\kappa_{\rm mag}/(2\kappa)$. The magnetic channel is suppressed by $T/M$ in momentum diffusion and leading in spin diffusion. A kick that ties the spin rotation to the momentum transfer, $\bvt=c_p\,\bk\times\bp$, as in kinetic theory, captures only the electric channel, because the magnetic precession needs no momentum transfer at order $\bk$; the magnetic channel must be added as a separate, spin-dependent coupling. 

\paragraph{Comparison with weak-coupling QCD.} The magnetic contribution to the polarization relaxation rate is $\Gamma_{\mathrm{pol},B}=2D_B=c_F^2\kappa_B/M^2$. At tree level, $c_F=1$. Introducing the Debye mass $m_D^2=g^2T^2(N_c+N_f/2)/3$ and the fundamental Casimir $C_F=(N_c^2-1)/(2N_c)$, the weak-coupling result for the static chromomagnetic correlator, Eq.~(4.33) of Ref.~\cite{Bouttefeux:2020ycy}, gives
\begin{equation}
\Gamma_{\mathrm{pol},B}
=\frac{g^2 C_F m_D^2 T}{6\pi M^2}
\left[\ln\frac{1}{\alpha_s}+\mathcal{O}(1)\right],
\end{equation}
where $\alpha_s=g^2/(4\pi)$. Independently, Hongo et al.~\cite{Hongo:2022izs} obtained the leading-logarithmic spin relaxation rate
\begin{equation}
\Gamma_s^{\mathrm{LL}}
=\frac{g^2 C_F m_D^2 T}{6\pi M^2}
\ln\frac{1}{g}.
\end{equation}
The two expressions have the same coefficient per logarithmic momentum interval. Their logarithms differ because of the infrared scales entering the respective calculations.

In Ref.~\cite{Hongo:2022izs}, the leading logarithm is extracted from momentum transfers $gT\ll q\ll T$, with the on-shell condition $q^0=\mathbf{v}\cdot\mathbf{q}$ for a slowly moving heavy quark. The static chromomagnetic correlator of Ref.~\cite{Bouttefeux:2020ycy} retains sensitivity to the nonperturbative magnetic scale $q\sim g^2T$. Consequently, $\ln(1/\alpha_s)=2\ln(1/g)+\mathcal{O}(1)$. A complete comparison of the integrated rates requires resolving the infrared contribution at finite heavy-quark velocity. Our numerical estimates employ the static correlator determined from lattice QCD.


\paragraph{Normalization and matching.} The product $c_F^2(\mu)\kappa_B(\mu)$ does not depend on the renormalization scale at leading order, because the anomalous dimension of the chromomagnetic coefficient compensates that of the color-magnetic correlator~\cite{Banerjee:2022gen,Bollweg:2025hqd,Laine:2021uzs}. HotQCD quotes $\kappa_B$ after the one-loop matching of Ref.~\cite{Laine:2021uzs}, i.e., the renormalization-group-invariant coefficient that enters the Lorentz force in momentum diffusion~\cite{Bollweg:2025hqd}. The spin precession involves instead $c_F^2\kappa_B$, whose matching coefficient differs at $\mathcal O(\alpha_s(M))$. Identifying $c_F^2\kappa_B$ with the HotQCD $\kappa_B$ at $c_F=1$ therefore neglects corrections of relative order $\alpha_s(M)$, which for charm, $\alpha_s(m_c)\approx0.4$, can amount to tens of percent. With the lattice input of Ref.~\cite{Bollweg:2025hqd} and the relativistic factor $\mathcal R_D$ of the electric channel, $\mathcal D_B/\mathcal D_E=10$--$17$ for charm and $13$--$38$ for bottom between $163$ and $500$~MeV.


\unitmark{S09}
\section*{S9. Term-by-term evaluation of the coefficients}

In this section every term of the drift and diffusion of Eq.~\eqref{eq:S-FPjoint} is evaluated for spin-independent scattering in an isotropic medium at rest, for an arbitrary kick coefficient $c_p(|\bp|)$, so that the results hold for the torque-free and for the Dirac kick. We do not assume $E_p\simeq M$ or $\sB_{ab}\propto\delta_{ab}$.

\paragraph{Moments.} For $w=w(|\bp|,|\bk|,\hat\bp\cdot\bk)$, the only tensors available are $\hat\bp$ and $\delta_{ab}$, and
\begin{equation}
\sA_a=\avg{k_a}=\gamma(|\bp|)\,p_a,\qquad \sB_{ab}=\avg{k_ak_b}=\kappa_T(|\bp|)\big(\delta_{ab}-\hat p_a\hat p_b\big)+\kappa_L(|\bp|)\,\hat p_a\hat p_b ,
\label{eq:S-mom}
\end{equation}
with $\kappa_T=\tfrac12\avg{|\bk_\perp|^2}$ and $\kappa_L=\avg{(\hat\bp\cdot\bk)^2}$. Every spin coefficient reduces to averages of the axial vector $\bk\times\bp$:
\begin{equation}
\avg{(\bk\times\bp)_i}=\gamma\,\epsilon_{ijl}p_jp_l=0,\qquad
\avg{(\bp\cdot\bk)(\bk\times\bp)_i}=\epsilon_{ijl}p_l\,\kappa_Lp_j=0,\qquad
\avg{(\bk\times\bp)_l(\bk\times\bp)_n}=\kappa_T\big(\delta_{ln}\bp^2-p_lp_n\big).
\label{eq:S-basic}
\end{equation}
Hence $\avg{|\bk\times\bp|^2}=2\kappa_T\bp^2$ and $\avg{(\bk\times\bp)\times((\bk\times\bp)\times\fs)}=-\kappa_T[\bp^2\fs+(\bp\cdot\fs)\bp]$. The rotation angle is an axial vector built from $\bp$ and $\bk$, so by rotation invariance and parity $\bvt=\Phi(\bp^2,\bp\cdot\bk,\bk^2)\,\bk_\perp\times\bp$ to all orders: a longitudinal kick does not turn the spin, and only $\kappa_T$ enters the spin sector.

\begin{table}[!htb]
\caption{Term-by-term contributions. Spin drift $\sC_{\fs_i}$ in units of $\tfrac12c_p^2\kappa_T$; spin diffusion $\sD_{\fs_i\fs_j}$ in units of $c_p^2\kappa_T$ ($\kappa_T$ part) and $c_p^2\kappa_L$ ($\kappa_L$ part); D1, D2, D3 are the three terms of $(H\bk)_i(H\bk)_j=c_p^2[p_ip_j(\bk\cdot\fs)^2-(\bp\cdot\fs)(p_ik_j+p_jk_i)(\bk\cdot\fs)+(\bp\cdot\fs)^2k_ik_j]$.}
\label{tab:boxes}
\renewcommand{\arraystretch}{1.45}\setlength{\tabcolsep}{6pt}
\begin{tabular}{llll}
\toprule
coefficient & term & $\kappa_T$ part & $\kappa_L$ part\\
\midrule
$\sC_{\fs_i}$ & C1: $H_{ia}\sA_a$ & $0$ (drag exerts no torque) & --\\
 & C2: $-E^{\rm rot}_{iab}\sB_{ab}$ & $0$ & $0$\\
 & C3: $-E^{\rm comp}_{iab}\sB_{ab}$ & $\bp^2\fs_i+(\bp\cdot\fs)p_i$ & $0$\\
\midrule
$\sD_{\fs_i\fs_j}$ & D1 & $\big(\fs^2-(\hat\bp\cdot\fs)^2\big)p_ip_j$ & $(\hat\bp\cdot\fs)^2p_ip_j$\\
 & D2 & $-(\bp\cdot\fs)(p_i\fs_j+p_j\fs_i)+2(\hat\bp\cdot\fs)^2p_ip_j$ & $-2(\hat\bp\cdot\fs)^2p_ip_j$\\
 & D3 & $(\bp\cdot\fs)^2\delta_{ij}-(\hat\bp\cdot\fs)^2p_ip_j$ & $(\hat\bp\cdot\fs)^2p_ip_j$\\
 & total & $(\bp\cdot\fs)^2\delta_{ij}-(\bp\cdot\fs)(p_i\fs_j+p_j\fs_i)+\fs^2p_ip_j$ & $0$\\
\midrule
$\sD_{p_a\fs_i}$ & & $c_p\kappa_T\big[p_i\fs_a-\delta_{ia}(\bp\cdot\fs)\big]$ & $0$\\
$\sD_{p_ap_b}$, $\sC_{p_a}$ & & $\kappa_T(\delta_{ab}-\hat p_a\hat p_b)$; $\gamma p_a$ & $\kappa_L\hat p_a\hat p_b$\\
\bottomrule
\end{tabular}
\end{table}

\paragraph{Result.} Collecting Table~\ref{tab:boxes},
\begin{align}
\partial_tf=\;&\partial_{p_a}\big(\gamma p_af\big)+\tfrac12\partial^2_{p_ap_b}\Big(\big[\kappa_T(\delta_{ab}-\hat p_a\hat p_b)+\kappa_L\hat p_a\hat p_b\big]f\Big)+\partial^2_{p_a\fs_i}\Big(c_p\kappa_T\big[p_i\fs_a-\delta_{ia}(\bp\cdot\fs)\big]f\Big)\nonumber\\
&+\partial_{\fs_i}\Big(\frac{c_p^2\kappa_T}{2}\big[\bp^2\fs_i+(\bp\cdot\fs)p_i\big]f\Big)+\frac12\partial^2_{\fs_i\fs_j}\Big(c_p^2\kappa_T\big[(\bp\cdot\fs)^2\delta_{ij}-(\bp\cdot\fs)(p_i\fs_j+p_j\fs_i)+\fs^2p_ip_j\big]f\Big),
\label{eq:S-FPfull}
\end{align}
which is Eq.~\eqref{eq:S-FPiso} and reduces to Eq.~\eqref{eq:S-FPNR} for $E_p\simeq M$ and $\kappa_L=\kappa_T=\kappa$. Checks: (i) every term is a total derivative; (ii) the spin length is conserved, $\fs_i\sC_{\fs_i}=\tfrac12c_p^2\kappa_T[\bp^2\fs^2+(\bp\cdot\fs)^2]=\tfrac12\sD_{\fs_i\fs_i}$, already for each $\bk$, where both sides equal $\tfrac12|\bvt_1\times\fs|^2$; (iii) a uniform spin distribution is stationary for any $f(\bp)$, since $\partial_{\fs_i}\sC_{\fs_i}=2c_p^2\kappa_T\bp^2=-\tfrac12\partial^2_{\fs_i\fs_j}\sD_{\fs_i\fs_j}$ and $\partial_{\fs_i}[p_i\fs_a-\delta_{ia}(\bp\cdot\fs)]=0$; (iv) the momentum sector is the standard HQ FP equation.

\paragraph{Momentum averages.} On the spin time scale $f=f_{\rm eq}(\bp)\chi(\fs,t)$, and for an isotropic $f_{\rm eq}$, $\avg{p_ip_jh(|\bp|)}_p=\tfrac13\delta_{ij}\avg{\bp^2h}_p$. With $U\equiv\avg{\kappa_Tc_p^2\bp^2}_p$, the two terms of the spin drift average to $\tfrac12U\fs_i$ and $\tfrac16U\fs_i$, and the three terms of the spin diffusion to $\tfrac13U\fs^2\delta_{ij}$, $-\tfrac23U\fs_i\fs_j$, and $\tfrac13U\fs^2\delta_{ij}$, so that
\begin{equation}
\avg{\sC_{\fs_i}}_p=2\mathcal D_E\,\fs_i,\qquad \avg{\sD_{\fs_i\fs_j}}_p=2\mathcal D_E\,\mathcal M_{ij},\qquad \mathcal D_E=\frac U3=\frac13\avg{\kappa_Tc_p^2\bp^2}_p ,
\label{eq:S-avg}
\end{equation}
which is Eq.~\eqref{eq:Rfac}. Substituting into the averaged equation and using $\partial_{\fs_j}(\fs_i\fs_j)=4\fs_i$, the drift cancels part of the diffusion, and $\partial_t\chi=\mathcal D_E(\fs\times\partial_{\fs})^2\chi$, Eq.~\eqref{eq:S-spinFP}: free rotational diffusion on the spin sphere. In the nonrelativistic limit, $c_p=\lambda/(2M^2)$, $\kappa_L=\kappa_T=\kappa=2MT\gamma$, and $\avg{\bp^2}_p=3MT$, so $\mathcal D_E=\lambda^2\kappa T/(4M^3)=\tfrac{\lambda^2}{2}(T/M)^2\gamma$.

\FloatBarrier

\unitmark{S10}
\section*{S10. Lattice estimates, boost-invariant expansion, and theoretical uncertainties}

\paragraph{Input.} We use Table~5 of the published version of Ref.~\cite{Bollweg:2025hqd}: the static coefficients $\kappa_E/T^3$ and $\kappa_B/T^3$, and the total coefficients $\kappa/T^3=(\kappa_E+\tfrac23\avg{\mathbf v^2}\kappa_B)/T^3$ of charm and bottom quarks, listed in Table~\ref{tab:lattice}. Several entries of the published table differ in the last digit from those of the arXiv versions; e.g., $\kappa_c/T^3=15.6$ and $2.9$ instead of $15.5$ and $3.0$ at $T=163$ and $500$~MeV. As in Ref.~\cite{Kumar:2026spin}, $m_c=1.27$~GeV and $m_b=4.18$~GeV, and $c_F=c_S=1$.

\paragraph{Electric channel.} For the relativistic average~\eqref{eq:Rfac} we approximate $\kappa_T(p)$ by the static $\kappa_E(T)$, i.e., we neglect the momentum dependence of $\kappa_T$; the magnetic part of the transverse momentum diffusion belongs to the magnetic channel. Then
\begin{equation}
\mathcal D_E=\frac{\kappa_E}{T^3}\,\frac{T^4}{4M^3}\,\mathcal R_D\Big(\frac TM\Big),\qquad
\mathcal R_D=\frac{4M^3}{3T}\,\frac{\int_0^\infty dp\,p^4e^{-E_p/T}/[E_p^2(E_p+M)^2]}{\int_0^\infty dp\,p^2e^{-E_p/T}},
\label{eq:S-Rfac}
\end{equation}
for the Dirac kick, with $\mathcal R_D=1-5T/M+\tfrac{325}{16}(T/M)^2+\dots$; numerically $\mathcal R_D=0.577$ ($0.252$) for charm and $0.832$ ($0.597$) for bottom at $T=163$ ($500$)~MeV. For the torque-free kick of kinetic theory, the Thomas term, $E_p^2$ in the integrand is replaced by $M^2$, and $\mathcal R=1-\tfrac{35}{16}(T/M)^2+\dots$, i.e., $0.975$ ($0.864$) for charm, the relativistic factor of Ref.~\cite{Kumar:2026spin}. Since the squared Thomas and Dirac kick coefficients approach unity in the static limit, the electric times of the two kicks differ only through $\mathcal R$.

\paragraph{Magnetic channel.} $2\mathcal D_B=\kappa_B/M^2$, Sec.~S8.

\paragraph{Tables.} Table~\ref{tab:lattice} lists the polarization relaxation times $\tau_{\rm pol}=1/(2\mathcal D)$ of both channels, shown in Fig.~\ref{fig:taus}(a), together with the momentum-relaxation time $\tau_p=2MT/\kappa$; the rotational-diffusion time is $\tau_s=2\tau_{\rm pol}$. The asymmetric lattice uncertainties are propagated as fully correlated. For $T=T_0(\tau_0/\tau)^{1/3}$ one has $d\tau=-3\tau_0T_0^3T^{-4}dT$, and
\begin{equation}
\Gamma=6\tau_0T_0^3\int_{T_f}^{T_0}dT\,\frac{\Ds}{T^4}=\frac{3c_S^2\tau_0T_0^3}{2M^3}\int_{T_f}^{T_0}dT\,\frac{\kappa_E}{T^3}\,\mathcal R_D\Big(\frac TM\Big)+\frac{3c_F^2\tau_0T_0^3}{M^2}\int_{T_f}^{T_0}\frac{dT}{T}\,\frac{\kappa_B}{T^3}.
\label{eq:S-Gamma}
\end{equation}
Figure~\ref{fig:taus}(b) evaluates $\Gamma$ with $\tau_0=0.6~\mathrm{fm}/c$ and $T_f=155$~MeV, interpolating $\kappa_{E,B}/T^3$ linearly in $T$ between the lattice points and extrapolating linearly from $163$ to $155$~MeV. The QGP lifetime is $\tau_f=\tau_0(T_0/T_f)^3=4.4$, $10.3$, and $20.1~\mathrm{fm}/c$ for $T_0=300$, $400$, and $500$~MeV. The memory factors are listed in Table~\ref{tab:memory}.

\paragraph{Theoretical uncertainties.} The lattice bands do not include the uncertainties of the leading-order formulas. (i) The magnetic rate is the leading term of an expansion in the velocity of the HQ. Its corrections, of relative order $\avg{\mathbf v^2}$, come from time dilation of the precession, from the motional field in the rest-frame field $\mathbf B'$ of Eq.~\eqref{eq:S-TL}, and from the velocity dependence of the color-magnetic correlator sampled by a moving HQ. For a J\"uttner distribution $\avg{\mathbf v^2}=0.29$, $0.45$, $0.53$, and $0.59$ for charm and $0.11$, $0.18$, $0.23$, and $0.28$ for bottom at $T=163$, $300$, $400$, and $500$~MeV. The electric channel, $\mathcal D_E/\mathcal D_B=0.06$--$0.10$ for charm and $0.03$--$0.07$ for bottom, is itself a correction of this order, $4$--$7$ times smaller than $\avg{\mathbf v^2}$ for charm and $4$--$5$ times for bottom; its relativistic factor $\mathcal R_D$ is shown because it is the part of the $\mathcal O(T/M)$ terms that the kick fixes. (ii) The identification of $c_F^2\kappa_B$ with the HotQCD $\kappa_B$ neglects $\mathcal O(\alpha_s(M))$ (Sec.~S8). (iii) The boost-invariant expansion with $T_f=155$~MeV is a schematic cooling history. As an illustration of (i), time dilation of the magnetic precession at fixed noise in the rest frame of the medium multiplies $\mathcal D_B$ by $\avg{M^2/E_p^2}$, which is $0.71$, $0.55$, $0.47$, and $0.41$ for charm and $0.89$, $0.82$, $0.77$, and $0.72$ for bottom at the same temperatures. The last columns of Table~\ref{tab:memory} and the dash-dotted lines of Fig.~\ref{fig:taus}(b) show the resulting memory factors. For charm the shift is comparable to the lattice band; the ordering of charm and bottom is unchanged.

\begin{table}[!htb]
\caption{Lattice input of Ref.~\cite{Bollweg:2025hqd} (published Table~5) and the resulting momentum-relaxation time $\tau_p=2MT/\kappa$ and polarization relaxation times $\tau^E_{\rm pol}=1/(2\mathcal D_E)$ (Dirac kick, relativistic average, Eq.~\eqref{eq:S-Rfac}) and $\tau^B_{\rm pol}=1/(2\mathcal D_B)$, in fm/$c$, for $c_F=c_S=1$, $m_c=1.27$~GeV, and $m_b=4.18$~GeV.}
\label{tab:lattice}
\renewcommand{\arraystretch}{1.3}\setlength{\tabcolsep}{4.5pt}
\begin{tabular}{ccc|cccc|cccc}
\toprule
 & & & \multicolumn{4}{c|}{charm} & \multicolumn{4}{c}{bottom}\\
$T$ (MeV) & $\kappa_E/T^3$ & $\kappa_B/T^3$ & $\kappa/T^3$ & $\tau_p$ & $\tau^E_{\rm pol}$ & $\tau^B_{\rm pol}$ & $\kappa/T^3$ & $\tau_p$ & $\tau^E_{\rm pol}$ & $\tau^B_{\rm pol}$\\
\midrule
163 & $14.3^{+3.1}_{-3.3}$ & $8.0^{+4.4}_{-3.4}$ & $15.6^{+3.3}_{-3.7}$ & 1.2 & 139 & 9.2 & $14.9^{+3.2}_{-3.5}$ & 4.2 & $3.4\times10^3$ & 100\\
174 & $12.0^{+2.9}_{-2.9}$ & $7.7^{+3.3}_{-3.1}$ & $13.2^{+3.3}_{-3.4}$ & 1.3 & 131 & 7.8 & $12.5^{+3.1}_{-3.1}$ & 4.4 & $3.2\times10^3$ & 85\\
188 & $9.3^{+2.9}_{-2.9}$ & $4.9^{+2.2}_{-2.2}$ & $10.1^{+3.3}_{-3.2}$ & 1.4 & 130 & 9.8 & $9.6^{+3.1}_{-3.0}$ & 4.9 & $3.1\times10^3$ & 106\\
195 & $8.7^{+2.9}_{-2.8}$ & $4.7^{+2.1}_{-2.1}$ & $9.5^{+3.3}_{-3.2}$ & 1.4 & 122 & 9.1 & $9.1^{+3.0}_{-3.0}$ & 4.8 & $2.9\times10^3$ & 99\\
220 & $6.8^{+2.4}_{-2.6}$ & $4.8^{+2.2}_{-2.3}$ & $7.7^{+2.9}_{-3.0}$ & 1.3 & 103 & 6.2 & $7.1^{+2.7}_{-2.8}$ & 4.8 & $2.3\times10^3$ & 67\\
251 & $5.8^{+2.1}_{-2.7}$ & $3.3^{+1.6}_{-1.7}$ & $6.6^{+2.5}_{-3.1}$ & 1.2 & 78 & 6.1 & $6.1^{+2.2}_{-2.9}$ & 4.3 & $1.7\times10^3$ & 66\\
293 & $4.4^{+2.2}_{-2.2}$ & $2.3^{+1.2}_{-1.3}$ & $5.0^{+2.5}_{-2.6}$ & 1.2 & 62 & 5.5 & $4.6^{+2.3}_{-2.3}$ & 4.2 & $1.2\times10^3$ & 60\\
352 & $3.7^{+1.6}_{-2.0}$ & $1.8^{+1.1}_{-1.1}$ & $4.2^{+1.9}_{-2.4}$ & 1.0 & 41 & 4.1 & $3.9^{+1.7}_{-2.2}$ & 3.4 & 740 & 44\\
400 & $3.1^{+1.4}_{-1.8}$ & $1.9^{+1.2}_{-1.1}$ & $3.7^{+1.8}_{-2.2}$ & 0.8 & 32 & 2.6 & $3.4^{+1.6}_{-2.0}$ & 3.0 & 555 & 28\\
444 & $2.9^{+1.4}_{-1.7}$ & $1.5^{+1.0}_{-1.0}$ & $3.4^{+1.7}_{-2.1}$ & 0.7 & 25 & 2.4 & $3.1^{+1.5}_{-1.9}$ & 2.7 & 407 & 26\\
500 & $2.5^{+1.2}_{-1.6}$ & $1.2^{+0.9}_{-0.8}$ & $2.9^{+1.5}_{-1.8}$ & 0.7 & 20 & 2.1 & $2.7^{+1.4}_{-1.7}$ & 2.4 & 309 & 23\\
\bottomrule
\end{tabular}
\end{table}

\begin{table}[!htb]
\caption{Memory factor $e^{-\Gamma}$ for the boost-invariant expansion of Eq.~\eqref{eq:S-Gamma}: both channels (electric and magnetic), the electric channel alone (Dirac kick), and both channels with the magnetic rate multiplied by $\avg{M^2/E_p^2}$ (illustrative $\mathcal O(T/M)$ correction, Sec.~S10). The ranges correspond to the upper and lower lattice values.}
\label{tab:memory}
\footnotesize\renewcommand{\arraystretch}{1.3}\setlength{\tabcolsep}{3pt}
\begin{tabular}{c|ccc|ccc}
\toprule
 & \multicolumn{3}{c|}{charm} & \multicolumn{3}{c}{bottom}\\
$T_0$ (MeV) & both & electric & both, $\avg{M^2/E_p^2}\mathcal D_B$ & both & electric & both, $\avg{M^2/E_p^2}\mathcal D_B$\\
\midrule
200 & 0.92 (0.89--0.95) & 0.995 (0.994--0.996) & 0.94 (0.92--0.97) & 0.993 (0.989--0.996) & 1.000 (1.000--1.000) & 0.993 (0.990--0.996)\\
300 & 0.59 (0.46--0.75) & 0.97 (0.96--0.98) & 0.70 (0.60--0.82) & 0.95 (0.93--0.98) & 0.999 (0.998--0.999) & 0.96 (0.94--0.98)\\
400 & 0.23 (0.11--0.46) & 0.91 (0.88--0.94) & 0.38 (0.24--0.60) & 0.88 (0.82--0.93) & 0.995 (0.994--0.997) & 0.89 (0.85--0.94)\\
500 & 0.045 (0.009--0.20) & 0.81 (0.75--0.88) & 0.13 (0.05--0.35) & 0.76 (0.66--0.87) & 0.990 (0.986--0.994) & 0.79 (0.70--0.89)\\
\bottomrule
\end{tabular}
\end{table}

\FloatBarrier

\FloatBarrier
\unitmark{S11}
\section*{S11. Numerical checks}
(i) \emph{Monte Carlo.} We simulated nonrelativistic Langevin dynamics, $d\bp=-\gamma\bp\,dt+\sqrt{\kappa_E}\,d\mathbf W$, with $M/T=10$, turning the spin at every step by $\bvt=c_p\,d\bp\times\bp$ at the midpoint momentum, the convention of Eq.~\eqref{eq:S-Hk} for a forward momentum increment, with $c_p=-1/[E_p(E_p+M)]$ (Dirac) or $1/[M(E_p+M)]$ (torque-free). At fixed $(\bp,\fs)$ the covariance $\avg{dp_a\,d\fs_i}/dt$ of $4\times10^6$ single steps reproduces the mixed block $c_p\kappa_E[p_i\fs_a-\delta_{ia}(\bp\cdot\fs)]$ of Eq.~\eqref{eq:S-coeffs} within $0.1\%$, with opposite signs for the two kicks. From a polarized ensemble of $6\times10^4$ trajectories, the decay rates of $\avg{\fs_z}$ and $\avg{P_2(\hat\fs_z)}$ agree with $2\mathcal D_E$ and $6\mathcal D_E$ within $0.5\%$ (the $\ell=2$ harmonic, absent from the Wigner function of a spin $\tfrac12$, tests the rotation algorithm), where $\mathcal D_E=\tfrac13\avg{\kappa_Ec_p^2\bp^2}=0.58\,\kappa_ET/(4M^3)$ for the Dirac kick and $0.82\,\kappa_ET/(4M^3)$ for the torque-free kick over the Gaussian momentum distribution at $M/T=10$. Adding the magnetic channel with $\kappa_B=0.1\kappa_E$, as a common random rotation of $\bp$ and $\fs$ with variance $\kappa_B\,dt/M^2$ per axis, gives the rates $2(\mathcal D_E+\mathcal D_B)$ and $6(\mathcal D_E+\mathcal D_B)$ within $0.3\%$ for $2\times10^5$ trajectories. (ii) \emph{Relativistic factors.} The expansions of $\mathcal R$ in Sec.~S10 follow from a symbolic expansion of the J\"uttner averages, and their values, as well as $\avg{\mathbf v^2}$ and $\avg{M^2/E_p^2}$, from direct quadrature. (iii) \emph{Lattice numbers.} Tables~\ref{tab:lattice} and \ref{tab:memory} and Fig.~\ref{fig:taus} were computed from the lattice input with Eqs.~\eqref{eq:S-Rfac} and \eqref{eq:S-Gamma}.

\end{document}